\documentclass[nofootinbib]{revtex4-2}

\usepackage{graphicx}
\usepackage{dcolumn}
\usepackage{bm}

\usepackage{tikzit}
\usepackage{subcaption}
\makeatletter
\AtBeginDocument{%
\long\def\@makecaption#1#2{%
  \par
  \vskip\abovecaptionskip
  \begingroup
   \small\rmfamily
   \leftskip\z@ \rightskip\z@ \parfillskip\z@ \@plus 1fil
   \hangindent\z@ \parindent\z@
   \let\footnote\@footnotemark@gobble
   #1\@caption@fignum@sep#2\par
  \endgroup
  \vskip\belowcaptionskip
}}
\makeatother

\usepackage{milostyle}

\hypersetup{
    colorlinks=true,
    linkcolor=blue,
    citecolor=magenta,
    filecolor=magenta,
    urlcolor=blue,
}

\definecolor{MMcolor}{RGB}{0,153,153}

\begin{document}

\title{Why 2D topological phases are classified by anyons, up to invertible states 
}

\author{Isaac Kim,$^1$ Alexei Kitaev,$^{2,3}$ Milo Moses,$^2$ and Daniel Ranard$^3$}

\affiliation{\protect\mbox{$^1$Department of Computer Science, University of California, Davis, CA, 95616, USA}\\
\protect\mbox{$^2$Department of Mathematics, California Institute of Technology, Pasadena, CA 91125, USA}\\
\protect\mbox{$^3$ Department of Physics, California Institute of Technology, Pasadena, CA 91125, USA}
}

\date{\today}

\begin{abstract}
In this paper we argue that any two topological states with the same anyon content are circuit-equivalent, up to stacking with an invertible state. Our proofs take place in a circuit-invariant version of the entanglement bootstrap formalism. A key technical ingredient in our proof is the introduction of a coarse-graining procedure which uses a constant-depth circuit of local quantum channels to take a generic point in a topological phase to a mixed-state fixed point model.
\end{abstract}

\maketitle

\section{Outline}

Conjecturally, (2+1)-dimensional topologically ordered phases are classified by pairs $(\cC, c_{-})$ where $\cC$ is a unitary modular tensor category (UMTC) and $c_-\in \bQ$ is a rational number, determined by $\cC$ modulo $8$ \cite{kitaev2006anyons, wen2016theory}. The UMTC describes the anyons of the theory, and the number $c_-$, called the chiral central charge, determines its energy transport properties along its edge.

\begin{figure}
\centering
\resizebox{0.45\linewidth}{!}{\input{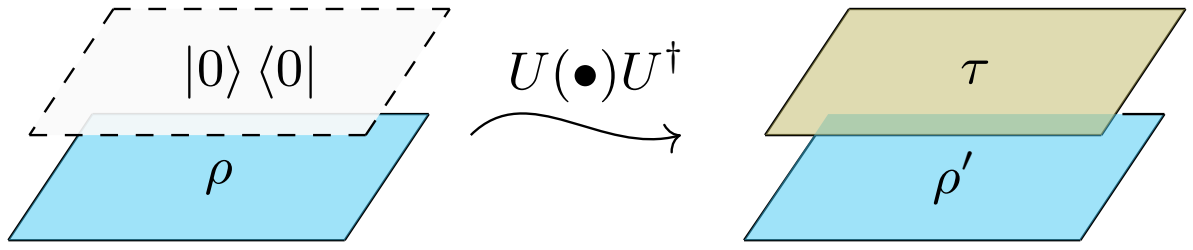}}
\caption{Given any two 2D genuine topological states with the same anyon content $\rho$, $\rho'$, there exists a stabilized constant-depth circuit of local unitaries which takes $\rho$ to a bilayer system whose bottom layer is $\rho'$ and whose top layer is an invertible genuine topological state $\tau$.}
\label{going-from-rho-to-rho-tensor-tau}
\end{figure}

It is the purpose of this article to make some progress on the proof of this classification result. A full proof would require us to take two topological states $\rho$, $\rho'$ with the same anyon theory and chiral central charge, and to construct a unitary circuit equivalence between them. In this note, we pursue the more modest goal of proving a classification result ``up to invertible states''. That is, given two topological states $\rho$, $\rho'$ with the same anyons we show how to construct a unitary circuit equivalence between $\rho$ and the stacked state $\rho'\otimes \tau$ for some invertible state $\tau$, as in Fig.~\ref{going-from-rho-to-rho-tensor-tau}. More detail about how this result fits into the overall goal of classifying phases is discussed in Section \ref{classification-subsection}.

Our results concern states that obey the entanglement bootstrap formalism \cite{shi2019seeing, shi2020fusion, shi2021entanglement, kim2024classifying, shi2025remote, li2025strict, kim2026upcoming}, which we call as \emph{genuine topological states}. Notably, we use the recent axioms advocated in Ref.~\cite{kim2026upcoming}. These axioms are relaxations of the original entanglement bootstrap axioms~\cite{shi2020fusion} and invariant under constant-depth quantum circuits, unlike the original axioms. However, these axioms still involve exact equalities and hence are not invariant under locality-preserving unitaries with nontrivial tails. In particular, it will have trouble capturing chiral phases. We discuss these issues further in Section \ref{chiral-issues}.


We now state our main results. Throughout this discussion the global Hilbert space is assumed to be a tensor product of finite-dimensional Hilbert spaces assigned to a discrete 2D lattice of sites. On every region $X$ in the plane, we use $\cH_{X}$ to denote the Hilbert space which is the tensor product of the on-site Hilbert spaces from sites in $X$. We use $\rho_X$ to denote the reduced density matrix of $\rho$ onto $\cH_{X}$. We denote by $\bL(\cH)$ the space of operators on $\cH$. We write $\mathsf D(\cH)=\{x\in\bL(\cH):x\geq 0,\ \tr x=1\}$ for the convex set of density operators on $\cH$.

$\newline$

\fbox{\parbox{\dimexpr\linewidth-2\fboxsep-2\fboxrule\relax}{
\begin{thrm}\label{main-result} Let $\rho$, $\rho'$ be genuine topological states on the sphere. Suppose further that $\rho$, $\rho'$ have the same anyon content, as defined in Appendix \ref{UMTC-extraction}. There exists an invertible state $\tau$, a product state $\ket{0}\bra{0}$, and a constant-depth circuit of local unitaries $U$ such that

\begin{equation}\label{main-eq}
    U (\rho\otimes \ket{0}\bra{0}) U^\dagger =\rho' \otimes \tau.
\end{equation}

\end{thrm}
}}

$\newline$

Additionally, we show that $\tau$ is essentially unique, in the sense that for any two states $\tau$, $\tau'$ making Eq.~\eqref{main-eq} true there is a constant-depth local unitary circuit with product-state ancillas connecting $\tau$ and $\tau'$. This is a corollary of the following result:

\begin{thrm}\label{secondary-theorem} Let $\rho,\tau$ be genuine topological states on the sphere. If there is a product state $\ket{0}\bra{0}$ and a constant-depth local unitary circuit $U$ such that
\begin{equation}
    U (\rho \otimes \tau)U^\dagger = \rho\otimes \ket{0}\bra{0},
\end{equation}
then there is a constant-depth local unitary circuit $V$ and a product state $\ket{0'}\bra{0'}$ such that $V (\tau \otimes \ket{0'}\bra{0'})V^\dagger$ is a product state.
\end{thrm}
\noindent
Here, we define $\tau$ to be \emph{invertible} if there exists another state $\tau'$, a product state $\ket{0}\bra{0}$, and a constant-depth local circuit of unitaries $U$ such that $U (\tau\otimes \tau')U^{\dagger}=\ket{0}\bra{0}$.

We call $\rho$ a {\em genuine topological state} if it is a quantum state on a 2D lattice satisfying axioms A0, A1', described below. Note these are informal versions of the two axioms in Ref.~\cite{kim2026upcoming}. There the two axioms were assumed to hold on a set of regions. The volume or those regions are $O(1)$, independent of the system size, so we shall simply refer to them as $O(1)$-size regions. Our precise mathematical setup requires several finite length scales, each with sufficiently large constant separation. The first length scale is system size - the genuine topological state is a state on a Hilbert space of a finite size patch. The second length scale is the length scale on wihch the axioms A0, A1' hold. Implicitly, this axiom length scale requires several sub-scales which dictate the sizes of the different regions $B,C,D,E$. This scales are discussed at length in Ref.~\cite{kim2026upcoming}.

\begin{figure}
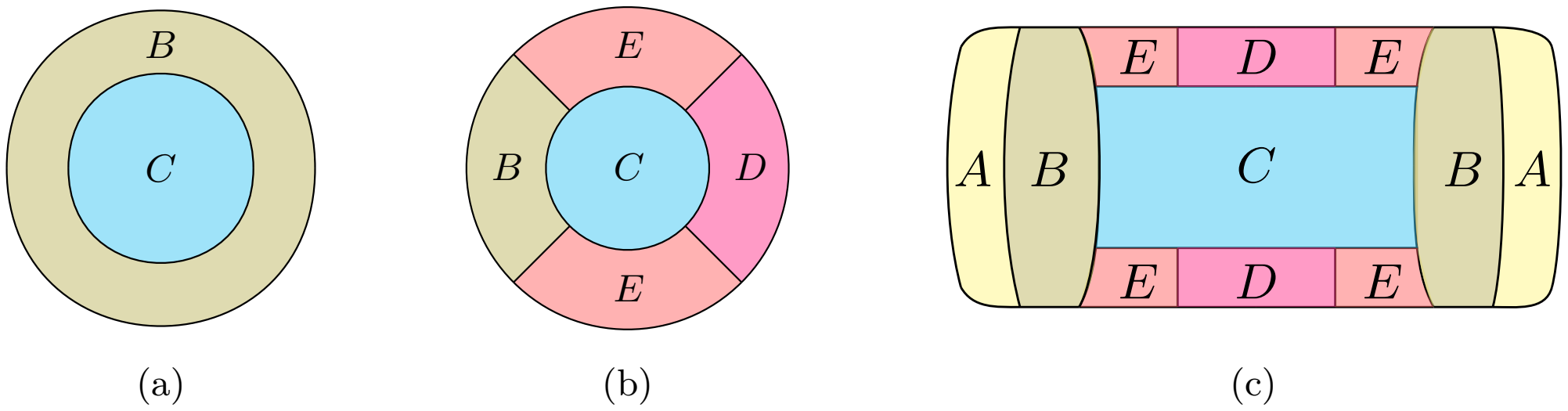

    \centering
    \begin{subfigure}[b]{0.16\linewidth}
        \centering
        \parbox[c][2.9cm][c]{\linewidth}{\centering\resizebox{\linewidth}{!}{\input{diagrams/A0-axiom.tikz}}}
        \subcaption{}
    \end{subfigure}%
    \hspace{0.05\linewidth}%
    \begin{subfigure}[b]{0.18\linewidth}
        \centering
        \parbox[c][2.9cm][c]{\linewidth}{\centering\resizebox{\linewidth}{!}{\input{diagrams/A1-axiom.tikz}}}
        \subcaption{}
    \end{subfigure}%
    \hspace{0.05\linewidth}%
    \begin{subfigure}[b]{0.31\linewidth}
        \centering
        \parbox[c][2.9cm][c]{\linewidth}{\centering\resizebox{\linewidth}{!}{\input{diagrams/merging-axiom.tikz}}}
        \subcaption{}
    \end{subfigure}
    
    \caption{
        (a) The regions used in the definition of the A0 axiom.
        (b) The regions used in the definition of the A1' axiom.
        (c) The regions used in the definition of the merging property of topological states, as stated in Proposition \ref{merging-A1'}.
    }
    \label{axioms}
\end{figure}

\begin{defn}[A0, local purifiability]A state $\rho$ is said to be {\em locally purifiable}\footnote{The name ``local purifiability'' comes from an alternate formulation of the axiom, as discussed in Proposition \ref{local-purifiability}} (or {\em satisfying A0}) if it satisfies the following condition. For all $O(1)$-size regions $BC$ with the topology depicted in Fig.~\ref{axioms}(a) and for all purifications $\rho_{ABC}$ of $\rho_{BC}$,

\begin{equation}
    \rho_{AC}=\rho_A\otimes \rho_C.
\end{equation}

\end{defn}

\begin{defn}[A1', local recoverability] A state $\rho$ is said to be {\em locally recoverable} (or {\em satisfying A1'}) if it satisfies the following condition. For all $O(1)$-size regions with the topology depicted in Fig.~\ref{axioms}(b) and for all purifications $\rho_{ABCDE}$ of $\rho_{BCDE}$, there exists a quantum channel $R_{BE\to BC}:\bL(\cH_{BE})\to\bL(\cH_{BC})$ such that

\begin{equation}
    R_{BE\to BC}[\rho_{ABE}]=\rho_{ABC}.
\end{equation}

\end{defn}

For any genuine topological state, we can define its anyon content using a method similar to that of Ref.~\cite{shi2020fusion}. However, our analysis requires some modifications because A1' is strictly weaker than the axiom A1 used in Ref.~\cite{shi2020fusion}. We defer these details to Appendix \ref{UMTC-extraction}. Moreover, we also show that every invertible state is a genuine topological state and that a genuine topological state is invertible if and only if its anyon content is trivial (Section \ref{dilation}).\footnote{Invertible states are alternatively characterized as those states satisfying a different recoverability axiom. In fact, this axiomatic foundation for invertible states was known several years before the axiomatic foundation for non-invertible states \cite{kitaev2013classification}.}.

Our proof strategy for Theorem \ref{main-result} is as follows. Instead of directly constructing a unitary circuit, we first construct a circuit of quantum channels. This circuit of quantum channels connects any two states with the same anyon content without the need to stack with an invertible state. That is, given any two states $\rho$, $\rho'$ with the same anyons we construct a constant-depth circuit of local channels $C$ such that $C[\rho]=\rho'$. Dilating the local channels in $C$ one by one yields a product state $\ket{0}\bra{0}$ and a state $\tau$ such that

\begin{equation}\label{dilated-C0C1}
    U(\rho\otimes \ket{0}\bra{0})U^{\dagger}=\rho'\otimes \tau.
\end{equation}

Note that the right-hand side of Eq.~\eqref{dilated-C0C1} is tensor-factorized since $\rho'$ is a pure state, since it is a genuine topological state on a sphere \cite{kim2026upcoming}. To show that $\tau$ is invertible, we compare the anyon content of each side. The state $U(\rho\otimes \ket{0}\bra{0}) U^{\dagger}$ has the same anyon content as $\rho$, and thus the same anyon content as $\rho'$. So, to make $\rho'\otimes \tau$ and $U(\rho\otimes \ket{0}\bra{0}) U^{\dagger}$ have the same anyon content, $\tau$ has no anyons. Thus, $\tau$ is invertible, finishing the proof.

The difficulty of the proof lies within the construction of the circuit of channels between $\rho$ and $\rho'$. To construct this circuit, we make use of an intermediate state $\rho^{\text{mix}}_{\cC}$, which depends only on the UMTC $\cC$ describing the anyon content. This mixed state has anyons described by the UMTC $\cC$, but does not satisfy our axioms of a genuine topological state. Namely, its entanglement entropy fails to satisfy an area law and therefore fails to satisfy the axiom A0. We define $\rho^{\text{mix}}_{\cC}$ in Section \ref{defining-rhoC}, and interpret it as a mixed-state topologically ordered state \cite{wang2025intrinsic, sohal2025noisy}.

The state $\rho^{\text{mix}}_{\cC}$ is understood as a canonical lattice mixed-state representative exhibiting the $\cC$ anyon theory. One way of constructing $\rho^{\text{mix}}_{\cC}$ is to use the equivalence $\cZ(\cC)\cong \cC\boxtimes \overline{\cC}$, where $\cZ$ is the Drinfeld center, and $\overline{\cC}$ is the dual category of $\cC$ defined by reversing the braiding of $\cC$. The Drinfeld center appears here because it describes the anyons of string-net models \cite{levin2005string, green2024enriched} (c.f. Section \ref{string-net-anyons}). The state $\rho^{\text{mix}}_{\cC}$ is obtained by proliferating the $\overline{\cC}$ degrees of freedom on a string-net.

In Sections \ref{circuit-construction}/\ref{universal-property} we construct constant-depth circuits of local channels back-and-forth between $\rho_{\cC}^{\text{mix}}$ and $\rho$ for any genuine topological state $\rho$ with anyon content $\cC$. That is, we construct circuits of local channels $C_0$, $C_1$ such that

\begin{equation}
    C_0[\rho]= \rho_{\cC}^{\text{mix}},\qquad C_1[\rho_{\cC}^{\text{mix}}]=\rho.
\end{equation}

Constructing these channels takes up the bulk of the work of the proof. The procedure involves a series of topological manipulations, and is formally similar to the classification of topological states with gapped domain walls presented in Ref. \cite{kim2024classifying}. This construction involves a step of coarse-graining, morally similar to renormalization group flow. It is this coarse graining step that allows us access to a universal renormalization fixed-point model like $\rho_{\cC}^{\text{mix}}$.

\begin{figure}
\centering
\resizebox{0.45\linewidth}{!}{\input{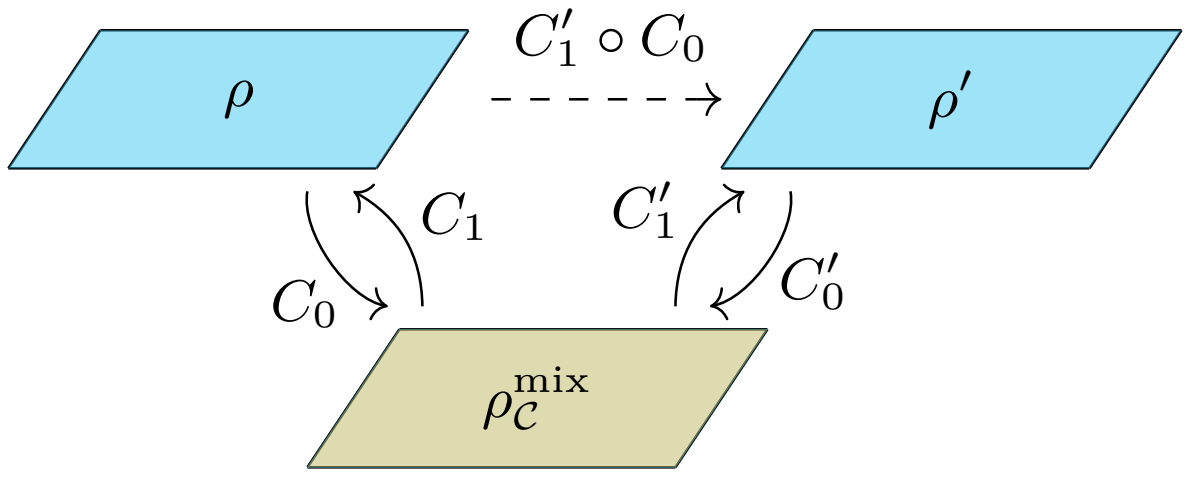}}
\caption{A schematic of how $\rho^{\text{mix}}_{\cC}$ is used in the proof of Theorem \ref{main-result}. We prove in Section \ref{circuit-construction} that for any two states $\rho$, $\rho'$ with anyon content described by the UMTC $\cC$, there exist circuits of local channels $C_0$, $C_1$, $C_0'$, $C_1'$ such that $C_0[\rho]=\rho_{\cC}^{\text{mix}}$, $C_1[\rho_{\cC}^{\text{mix}}]=\rho$, $C_0'[\rho']=\rho_{\cC}^{\text{mix}}$, and $C_1'[\rho_{\cC}^{\text{mix}}]=\rho'$. Composing $C_0$ and $C_1'$ we get a circuit of local channels from $\rho$ to $\rho'$.}
\label{main-theorem-proof-structure}
\end{figure}

So, given any two states $\rho$, $\rho'$ with the same anyon content, there are channels $C_0,C_1'$ such that $C_0[\rho]=\rho_{\cC}^{\text{mix}}$ and $C_1'[\rho_{\cC}^{\text{mix}}]=\rho'$. Thus, $C=C'_1\circ C_0$ satisfies $C[\rho]=\rho'$. This setup is depicted in Fig.~\ref{main-theorem-proof-structure}. Dilating this channel is enough to conclude the proof, as described before.

The proof of Theorem \ref{secondary-theorem} is easier than the proof of Theorem \ref{main-result}. It is contained entirely within Section \ref{secondary-thrm-proof}.

\section{Defining $\rho_{\cC}^{\mathrm{mix}}$}
\label{defining-rhoC}

In this section we define $\rho_{\cC}^{\text{mix}}$, a highly-excited mixed string-net state which is central in our overall proof strategy, with respect to an input UMTC $\cC$. We define the state $\rho_{\cC}^{\text{mix}}$ using a lattice model borrowed from Corey Jones \cite[Remark 3.5]{green2024enriched}. We then give two physical interpretations of $\rho_{\cC}^{\text{mix}}$.

\begin{figure}
\centering
\resizebox{0.35\linewidth}{!}{\input{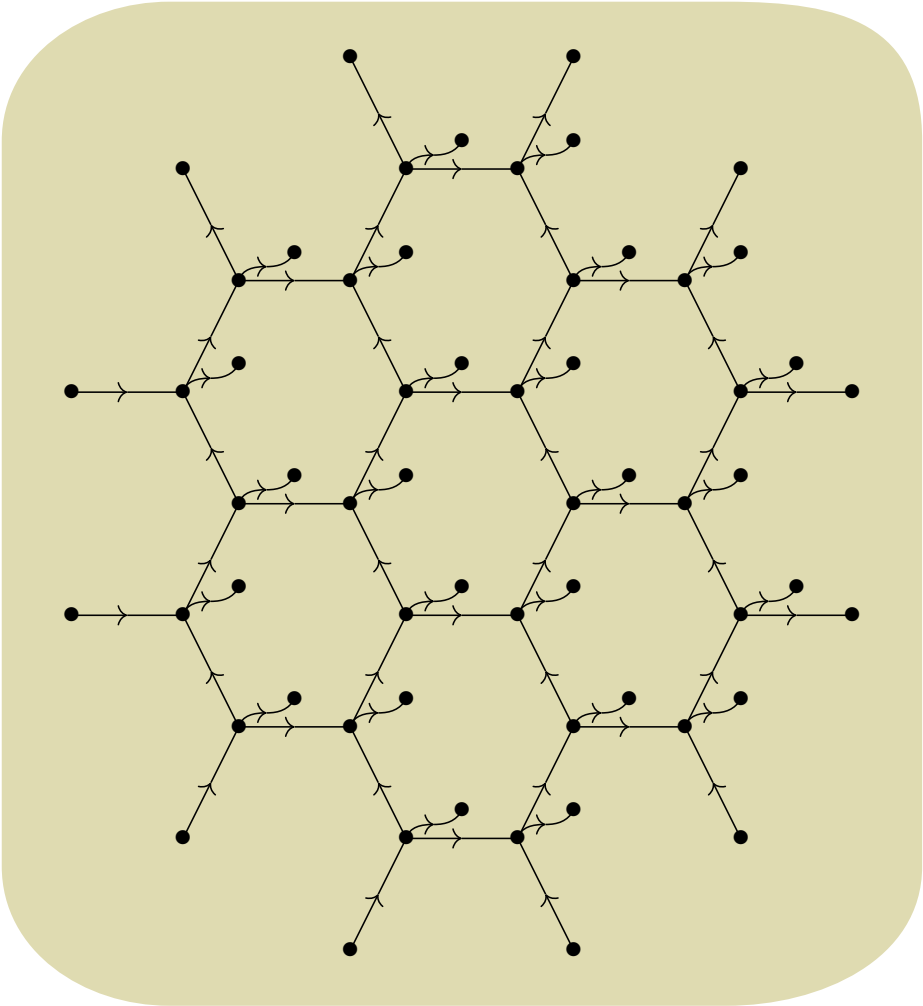}}
\caption{The enriched string-net model we use to define $\rho_{\cC}^{\text{mix}}$ has degrees of freedom living on the vertices of a 2D lattice with a dangling edge at each bulk vertex. The danging vertices are pointing upwards, out of the page.}
\label{lattice-model}
\end{figure}

We begin by recalling the enriched string-net model of Ref. \cite[Remark 3.5]{green2024enriched}. This model is defined with respect to an oriented lattice with dangling edges at every vertex, as depicted in Fig.~\ref{lattice-model}. The Hilbert space is given by $\bigotimes_{v}\cH_v$ where $v$ runs over the non-dangling vertices of the lattice, and

\begin{equation}
    \cH_v=\bigoplus_{a_1\ldots a_n\in\Irr(\overline{\cC})}\Hom_{\cC}(\bone, a^{c_1}_1\otimes\cdots\otimes a_n^{c_n})
\end{equation}

where $\Irr(\overline{\cC})$ is the set of simple objects of the dual category $\overline{\cC}$,  the simple objects $a_1\ldots a_n$ label the edges touching $v$ arranged in an arbitrary order, and $c_i=+1$ if the $i$th edge is outgoing, and $c_i=-1$ if the $i$th edge is incoming, where $a^{-1}=\overline{a}$ is the dual of $a$ by convention. 

The Hamiltonian for this model is

\begin{equation}
    H=-\sum_{\ell} A_\ell -\sum_p B_p - \sum_v C_v
\end{equation}

The terms are defined as follows. The symbol $\ell$ runs over the edges, and $A_\ell$ enforces that the incoming and outgoing edge have the same label. The symbol $v$ runs over the dangling vertices, and $C_v$ enforces that the label on the dangling vertex is $\bone$. The symbol $p$ runs over plaquettes, and corresponds to the insertion of a maximally mixed anyon loop in the plaquette, and resolving the inserted loop into the lattice using $F$-moves. Note that this resolution involves passing through dangling vertices, and so uses the braiding on $\cC$, unlike the usual Levin-Wen string-net\footnote{This point becomes relevant in the following situation. The usual Levin-Wen string-nets do not depend on braiding structure \cite{levin2005string}. Given non-equivalent UMTCs whose underlying fusion categories are equivalent, such as the toric code and the 3-fermion model, this means that $\rho_{\cC}^{\text{mix}}$ can be composed out of excitations on top of the same base string-net state. Importantly, however, $\rho_{\cC}^{\text{mix}}$ will not be the same for toric code and the 3-fermion model. This is because even though the toric code and 3-fermion models have the same Drinfeld center, the way they sit within that center is different so the string-operators used to proliferate $\overline{\cC}$-type anyons will be different. In our current situation we are not using string-operators, and instead the difference in $\rho_{\cC}^{\text{mix}}$ between toric code and 3-fermion comes from the fact that the enriched string-net model depends on braiding.} The formula for $B_p$ is written explicitly in \cite[Remark 3.5]{green2024enriched}.

Given any state on $\bigotimes_{v}\cH_v$ satisfying all of the $A_\ell$ terms, the morphisms at the vertices can be composed to give a map in $\Hom_{\overline{\cC}}(\bone, a_1^{c_1}\otimes\cdots\otimes a_m^{c_m})$ where $a_1\ldots a_m$ label the boundary vertices and dangling vertices, and $c_i=\pm 1$ depending on whether the label goes into or out of the bulk. To perform this composition one must perform some braiding operations, so the morphism obtained by doing this composition is only canonical up to composing with some braiding maps.

It is an extension of the results in Ref. \cite{green2024enriched} that given any morphism $\Hom_{\overline{\cC}}(\bone, a_1^{c_1}\otimes\cdots\otimes a_m^{c_m})$, there is a unique state in $\bigotimes_{v}\cH_v$ satisfying all of the $A_\ell$ and $B_p$ terms which induces the morphism. In this way, the states simultaneously satisfying all of the $A_\ell$ and $B_p$ terms are identified with elements of $\Hom_{\overline{\cC}}(\bone, a_1^{c_1}\otimes\cdots\otimes a_m^{c_m})$.

On the sphere, there are no boundary edges. Additionally, we choose the orientations so that all of the dangling legs have outgoing orientation. So, the simultaneous ground states of the $A_\ell$ and $B_p$ terms correspond to elements of $V^{a_1\ldots a_n}_{\bone}=\Hom_{\cC}(\bone, a_1\otimes\cdots\otimes a_n)$ where $a_1\ldots a_n$ are labels on the dangling edges. We define $\rho_{\cC}^{\text{mix}}$ as the mixed state

\begin{equation}
\label{n-hole-mult}
\rho_{\cC}^{\text{mix}}=\frac{1}{\cD^{2n-2}}\sum_{a_1\ldots a_n\in \overline{\cC}}d_{a_1}\cdots d_{a_n}N^{a_1\ldots a_n}_{\bone}\rho_{V^{a_1\ldots a_n}_{\bone}}^{\text{max}}.
\end{equation}

Here, $\cD$ is the global quantum dimension of $\cC$, $a_1\ldots a_n$ run over simple objects in $\overline{\cC}$, $d_{a}$ is the quantum dimension of $a$, $N^{a_1\ldots a_n}_{\bone}$ is the fusion coefficient, and $\rho_{V^{a_1\ldots a_n}_{\bone}}^{\text{max}}$ is the maximally mixed density matrix on $V^{a_1\ldots a_n}_{\bone}$. 

The state $\rho_{\cC}^{\text{mix}}$ is positive and Hermitian by construction, and a standard computation using fusion rules shows that $\tr(\rho_{\cC}^{\text{mix}})=1$. So, $\rho_{\cC}^{\text{mix}}$ is a valid density matrix. Moreover, since braiding maps are unitary, postcomposing with any braiding operation on $a_1\ldots a_n$ would correspond to a change of orthonormal basis. Since changes of basis do not affect the maximally mixed state, $\rho_{\cC}^{\text{mix}}$ does not depend on the choice of ordering of the dangling vertices, and is intrinsic to the lattice.

We now give some physical intuition for $\rho_{\cC}^{\text{mix}}$. A first perspective comes from unpacking the source of the lattice model in \cite[Remark 3.5]{green2024enriched}. In Ref. \cite{green2024enriched}, the authors study lattice constructions for the Walker-Wang model. The construction in Remark 3.5 is obtained by taking the $\overline{\cC}$ boundary of the Walker-Wang model with the UMTC $\overline{\cC}$ as input, and restricting to just the boundary. The dangling legs in the model are legs which would have been going into the bulk Walker-Wang degrees of freedom. The state $\rho_{\cC}^{\text{mix}}$ is the state which is obtained by taking a ground state of the bulk Walker-Wang model and tracing out the bulk, leaving only a mixed state on the boundary.

A second interpretation of $\rho_{\cC}^{\text{mix}}$ comes from the theory of mixed state topological order. It is argued in \cite[Remark 3.5]{green2024enriched} that isolated violations of the $C_v$ terms correspond to $\overline{\cC}$-type excitations of the string-net. So, the state $\rho_{\cC}^{\text{mix}}$ is a string-net with proliferated $\overline{\cC}$-type excitations. Thus, $\rho_{\cC}^{\text{mix}}$ is a string-net with $\cZ(\cC)\cong \cC\boxtimes \overline{\cC}$ anyons, with the $\overline{\cC}$-type excitations proliferated so that only $\cC$-type excitations remain. This sort of proliferation of non-bosonic excitations is studied within the context of mixed-state topological order, where it is interpreted as a non-bosonic condensation \cite{wang2025intrinsic,sohal2025noisy}.

\newpage
\section{Constructing circuits to-and-from $\rho_{\cC}^{\mathrm{mix}}$}\label{circuit-construction}

In this section, we demonstrate how to construct circuits to-and-from $\rho_{\cC}^{\text{mix}}$, given any genuine topological state $\rho$ with anyon content $\cC$. The endpoint of this section is a pair of circuits back and forth from $\rho$ to some string-net state; we argue in Section \ref{universal-property} that this string-net state is actually equal to $\rho^{\text{mix}}_\cC$. An important ingredient in our construction is the following result, due to Kim-Kitaev-Ranard \cite{kim2026upcoming}:

\begin{prop}\label{merging-A1'} Let $\rho$ be a genuine topological state. For all $O(1)$-size regions with the topology depicted in Fig.~\ref{axioms}(c), there exists a channel $R_{BE\to BC}$ such that

\begin{equation}
    R_{BE\to BC}[\rho_{ABE}]=\rho_{ABC}.
\end{equation}

\end{prop}

Note that this recovery map is not required to respect purifications---this is a consequential distinction. A genuine topological state satisfies the modified version of Proposition \ref{merging-A1'} in which $A$ is a purifying region if and only if it is invertible.

\subsection{Mapping to a network of tubes}
\label{tube-network}

\begin{figure}
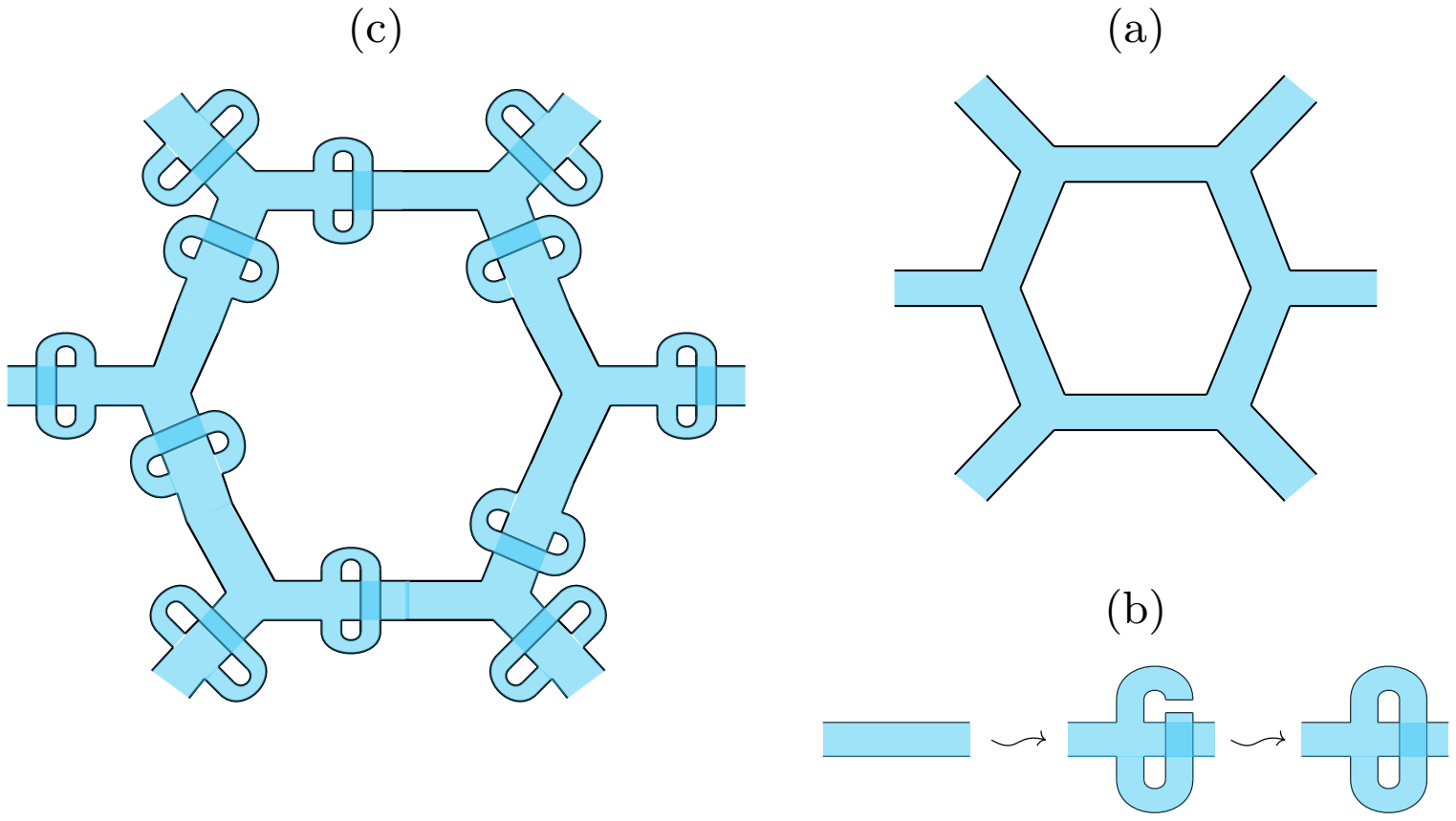

    \centering
    \begin{subfigure}[t]{0.3\linewidth}
        \centering
        \renewcommand{\thesubfigure}{c}
        \subcaption{}
        \resizebox{\linewidth}{!}{\input{diagrams/handlefull-colored.tikz}}
    \end{subfigure}%
    $\,\,\,\,$
    \begin{subfigure}[t]{0.25\linewidth}
        \centering

        \begin{subfigure}[t]{\linewidth}
            \centering
            \renewcommand{\thesubfigure}{a}
            \subcaption{}
            \resizebox{0.8\linewidth}{!}{\input{diagrams/fat-hexagon.tikz}}
        \end{subfigure}

        \vspace{1em}

        \begin{subfigure}[t]{\linewidth}
            \centering
            \renewcommand{\thesubfigure}{b}
            \subcaption{}
            \resizebox{\linewidth}{!}{\input{diagrams/handle-adder.tikz}}
        \end{subfigure}

    \end{subfigure}

    \caption{
        (a) To construct a channel from a genuine topological state in 2D to $\rho_{\cC}^{\text{mix}}$, we start by tracing out some separated regions, putting $\rho$ onto a fattened 1D lattice. (b) To make handles we first apply the recovery maps A1', and then to complete the process we apply the merging map of Proposition \ref{merging-A1'}. (c) The genuine topological state after handles have been attached at every edge.
    }
    \label{adding-handles}
\end{figure}

The first step of our process is to take $\rho$, which is defined on a large two-dimensional sphere, and to trace out the interiors of large separated regions, putting $\rho$ onto a fattened lattice. On each of the edges of the fattened lattice, we attach a {\em handle} as follows. We grow the state using the recovery map A1' to start making the handle, and then we complete the handle by using themerging channel from Proposition \ref{merging-A1'}. This process\footnote{The method of immersed handles is essentially the standard ``Kirby torus trick'' \cite{shi2025remote}. An older and spiritually similar use of immersed regions for reasoning about topological phases is found in Section 2 of Ref. \cite{kitaev2003fault}.} is depicted in Fig.~\ref{adding-handles}.

\begin{figure}
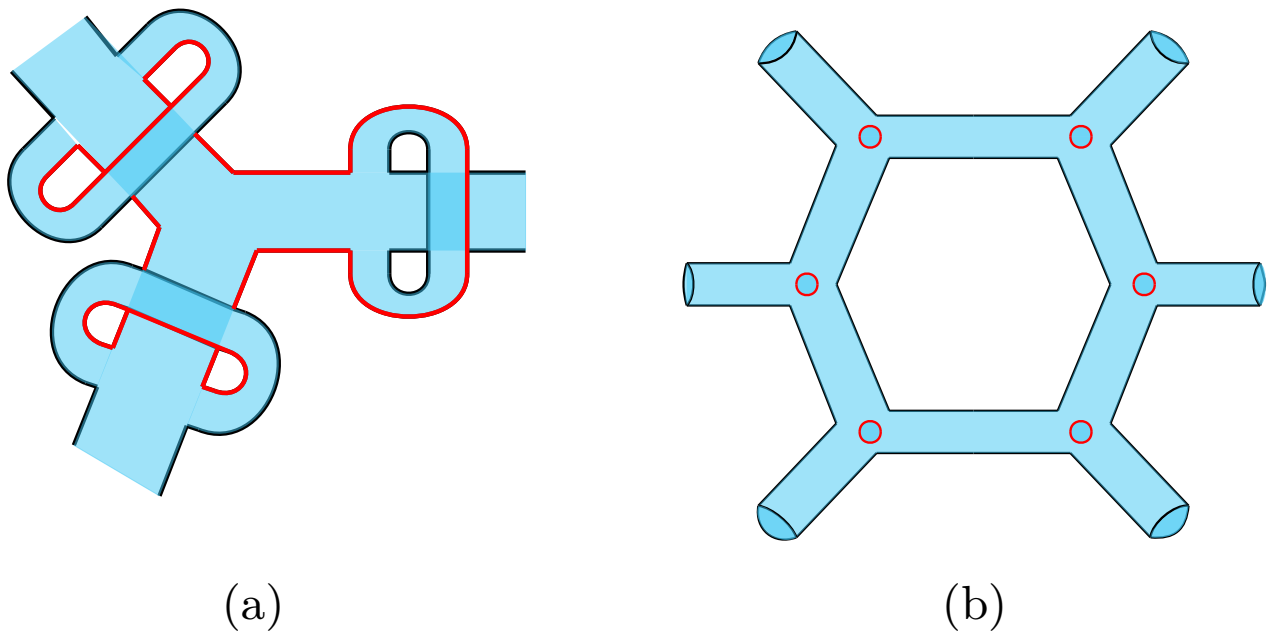

    \centering
    \begin{subfigure}[b]{0.23\linewidth}
        \centering
        \resizebox{\linewidth}{!}{\input{diagrams/handle-vertex.tikz}} 
        \subcaption{}
    \end{subfigure}%
    \quad\quad
    \begin{subfigure}[b]{0.23\linewidth} 
        \centering
        \resizebox{\linewidth}{!}{\input{diagrams/tube-network.tikz}}
        \subcaption{}
    \end{subfigure}
    
    \caption{
        (a) Continuing the process of constructing channels from $\rho$ to $\rho_{\cC}^{\text{mix}}$ depicted in Fig.~\ref{adding-handles}, we consider the boundaries of the handles adjacent to a given vertex. These boundaries form topological annuli.
        (b) Contracting the topological annuli at each vertex region to become geometric annuli, the geometry of states becomes that of a network of tubes with punctures at each vertex.
    }
    \label{topological-manipulations}
\end{figure}

At every vertex the boundaries of the adjacent handles form a topological circle. We can thus rearrange the state using manipulations to make it a network of tubes with holes at every vertex, as depicted in Fig.~\ref{topological-manipulations}. Note that in this step we are not performing any operations on the state---we are only changing the geometry we are assigning to the sites of the many-body Hilbert space. Since the entire process only involved performing partial traces and local recovery maps, it is a constant-depth circuit of local channels. The resulting state is a many-body quantum state living on a tube network, with holes on the top layer at the vertices of the network.

Importantly, this topological manipulation involves flipping all of the handles, so that the regions which were previously the tops of the handles become the bottom. This allows us to consider the top layer of the state as being in the conjugate topological phase to $\rho$, hosting $\overline{\cC}$-type anyons\footnote{The category $\overline{\cC}$ is defined by applying a mirror-image to the braiding conventions of $\cC$, so applying a spatial flip to a state with $\cC$ anyons results in a state with $\overline{\cC}$ anyons.}.

\subsection{Flattening the state}
\label{flattening-the-state}

At this point in the process, we are broadly in the position to apply a construction due to Ranard and Kim \cite{kim2024classifying}. In this construction, one is able to map any genuine topological state with gappable boundary to a string-net state. In the network of tubes, the folded edges serve the role of the gapped boundary necessary to apply their procedure. Since the situation is slightly different we cannot apply their result as is, but thankfully the presence of bulk string operators endows our setup with extra structure which simplifies the procedure. We therefore make liberal use of the formalism of string operators developed in Appendix \ref{UMTC-extraction}.

Our next move is to apply {\em disentanglers} to the edges of the tube network, as well as to annular regions surrounding the punctures. Conditioned on the sector of the edges of the network, these disentanglers factor the state into  a product state on smaller regions. The disentangler is constructed in two steps. First, we construct a disentangler which works conditioned on the fact that the edge is in the vacuum sector. Then, we use string operators to make a disentangler which works for all edge sectors. 


The vacuum disentangler at a distinguished edge region $E$ is defined as follows. We consider the state $\ket{\psi}$ obtained by taking the edge $E$ in the vacuum sector and capping off the boundary of the edge with purifications, as discussed in Section \ref{A0-parent-ham}. We consider another state $\ket{\psi'}$ defined by starting with the vacuum on $E$, tracing out an annulus in the middle of $E$ to disconnect the two halves of the edge, and then capping off all four boundary components with purifications. The states $\ket{\psi}$ and $\ket{\psi'}$ look identical on the complement of the interior of the edge. By Uhlmann's theorem, they therefore differ by an isometry $V_\bone$ localized to the interior of the edge. In particular, $V_\bone$ does not touch the purifying regions that were added to define $\ket{\psi}$. Our vacuum disentangler is defined to be $V_{\bone}$.

\begin{figure}
\resizebox{0.75\linewidth}{!}{\input{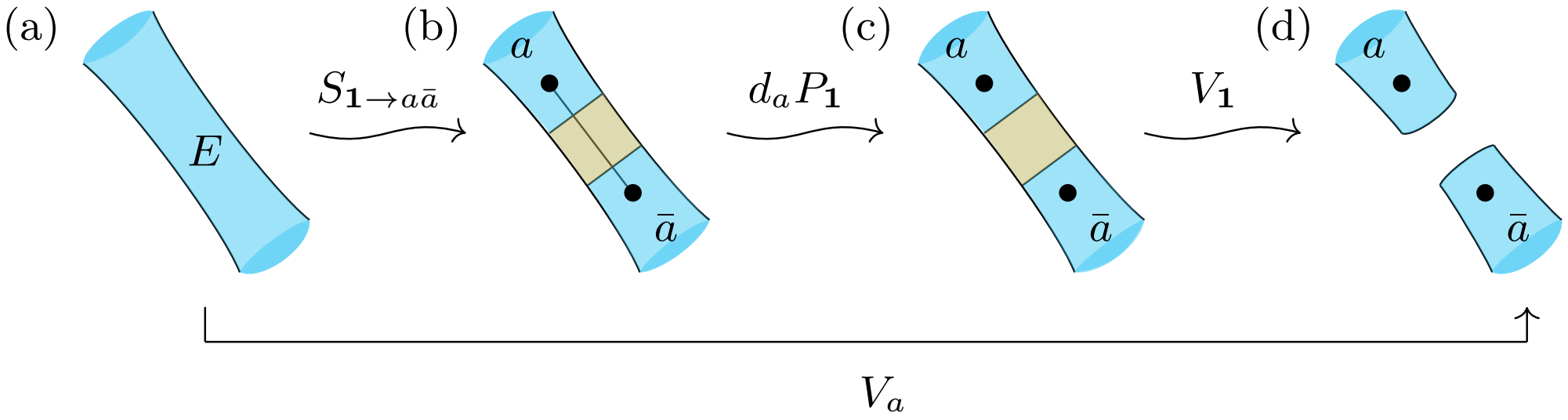}}
\caption{Defining the edge disentangler on an edge $E$. (a) The edge disentangler acts by an isometry which depends on the anyon sector the edge is in $E$. This isometry is defined via Uhlmann's theorem to act the same as a certain composition of channels when acting on the vacuum state on $E$, with local purifications added to the boundary of $E$ as discussed in Section \ref{A0-parent-ham}. (b) The first step in the edge disentangling is to apply the splitting operator which creates a pair of $a$ and $\overline{a}$ near the boundary of the edge. (c) The region between the $a$ and $\overline{a}$ anyons is in the state $\rho^{a\overline{a}}_{\text{merge}}$ by Proposition \ref{fusion-prob}. We apply the operator $d_a P_\bone$ which projects onto the vacuum sector in the middle region, yielding a normalized state with anyons at the boundary of the edge and vacuum anyon sector along the interior of the edge. (d) We then apply the vacuum disentangler $V_\bone$. The resulting state looks identical to the initial state away from the interior of the edge. So, by Uhlmann’s theorem, there is an isometry localized to the interior of the edge which performs this full process. }
\label{edge-disentangler}
\end{figure}

Next, we define the full disentangler on the distinguished edge $E$, as illustrated in Fig.~\ref{edge-disentangler}. The process is a channel which acts by an isometry conditioned on the anyon sector around $E$. Suppose that $E$ is in sector $a$. By the factorization of extreme points (Lemma \ref{annulus-factorization}), we can cap off the edges of $E$ with purifying regions. We call this pure state $\ket{\psi^a}$. We now act on $\ket{\psi^a}$ by the following composition of maps. First we apply an operator on $E$ which nucleates an $a\otimes \overline{a}$ pair across to the opposite boundaries of the edge. Then, we project onto the state which has trivial charge around $E$, and multiply by the quantum dimension $d_a$. Then, we apply the vacuum disentangler. We call the resulting state $\ket{\psi'^a}$. The state $\ket{\psi'^a}$ is normalized by Proposition \ref{fusion-prob}. The states $\ket{\psi^a}$ and $\ket{\psi'^a}$ look identical on the complement of the interior of the edge. Therefore, by Uhlmann's theorem, they differ by an isometry $V_a$ localized to the interior of the edge. The full edge disentangler is defined as the channel which conditionally applies $V_a$ depending on the anyon sector $a$ around the edge $E$.

\begin{figure}
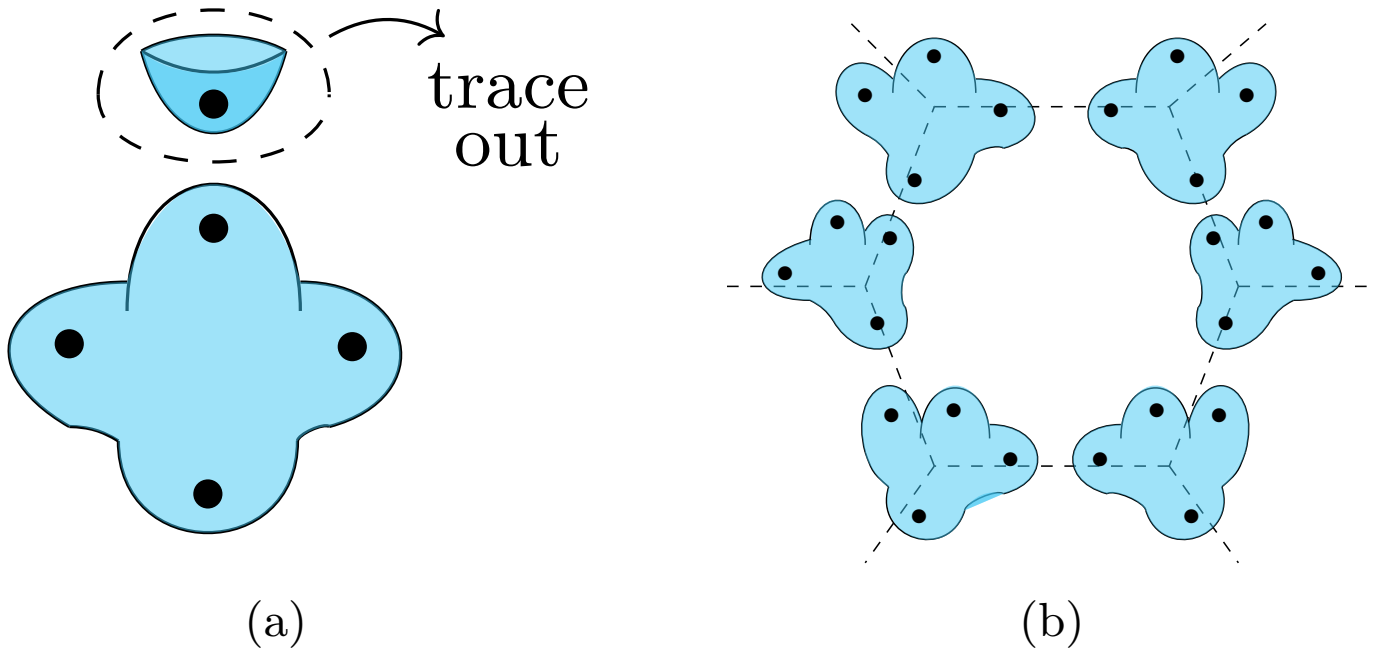

    \centering
    \begin{subfigure}[b]{0.25\linewidth}
        \centering
        \resizebox{\linewidth}{!}{\input{diagrams/knuckle.tikz}} 
        \subcaption{}
    \end{subfigure}%
    \quad\quad
    \begin{subfigure}[b]{0.25\linewidth} 
        \centering
        \resizebox{\linewidth}{!}{\input{diagrams/knuckle-network.tikz}}
        \subcaption{}
    \end{subfigure}
    
    \caption{
        (a) The geometry obtained after applying edge disentanglers to all of the edges around a vertex, including the annular region around the puncture. The half-spheres above the vertex regions are traced out.
        (b) The geometry obtained after applying the full edge disentangling process.
    }
    \label{knuckled}
\end{figure}

After applying the edge disentangler, $\rho$ is mapped to a state supported on a Hilbert space which is the tensor product of Hilbert spaces associated to each vertex region, as well as having small half-spheres above every region. We trace out the half-spheres, resulting in a state with just the vertex regions, depicted in Fig.~\ref{knuckled}. This final tracing process is reversible since the half-sphere can be re-created using channels conditioned on the edge sectors.

\subsection{Mapping to diagramatics}
\label{mapping-to-diagramatics}

In Section \ref{flattening-the-state}, we mapped a genuine topological state $\rho$ onto a geometry which is a disjoint union of topological spheres with excitations. We now demonstrate how to map into a string-net state. By the discussion of Appendix \ref{UMTC-extraction}, states on the sphere with marked excitations correspond to morphisms in the underlying UMTC. Since the excitations lived on the top layer of the sphere and the top layer is in the $\overline{\cC}$ phase, this means that we extract from each sphere a $\overline{\cC}$-morphism. Going the other way, every morphism can be turned into a state on the sphere by applying the corresponding string operator.

Thus, we can map our state to the Hilbert space which is a tensor product of $\overline{\cC}$ hom-spaces on each vertex region. More precisely, the Hilbert space is $\bigotimes_{v}\cH_v$ where $\cH_v=\bigoplus_{a_1\ldots a_n\in \Irr(\overline{\cC})}\Hom(\bone, a_1^{c_1}\otimes\cdots\otimes a_n^{c_n})$ where $a_1\ldots a_n$ label the edges touching $v$ arranged clockwise, and $c_i=+1$ if the $i$th edge is outgoing, and $c_i=-1$ if the $i$th edge is ingoing. This is also the Hilbert space on which $\rho_{\cC}^{\text{mix}}$ lives, by definition.

Performing this mapping to string-nets naively, however, does not result in the state $\rho_{\cC}^{\text{mix}}$. We need to introduce some phase factors dependent on the Frobenius-Schur indicators $\kappa_a$ associated to the objects labeling some of the legs. In particular, using the convention that $\sqrt{1}=1$ and $\sqrt{-1}=i$, we use the mapping

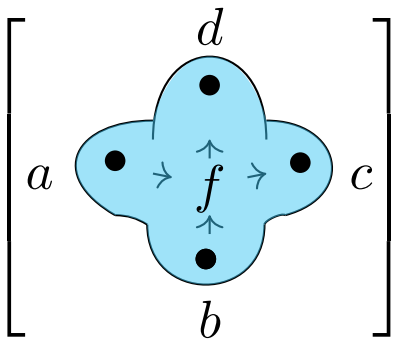
\begin{equation}
\left[f:a\otimes b\to c\otimes d\right]\mapsto \left[\input{diagrams/knuckle-formula.tikz}\right]\cdot \sqrt{\kappa_a}\sqrt{\kappa_b}\sqrt{\kappa_c}.
\end{equation}

We denote the entire mapping-to-string-nets procedure by $C_0$, so that the obtained string-net state is $C_0[\rho]$. We argue in the following sections that $C_0[\rho]=\rho_{\cC}^{\text{mix}}$. Right now, we argue that $C_0[\rho]$ satisfies all of the $A_\ell$ and $B_p$ terms in the string-net Hilbert space of Section \ref{defining-rhoC}. The $A_\ell$ terms are satisfied because in the edge disentangling picture the label on the source vertex is the dual of the label of the target vertex for every edge by construction, which is exactly what the $A_\ell$ Hamiltonian term demands.

\begin{figure}
\resizebox{\linewidth}{!}{\input{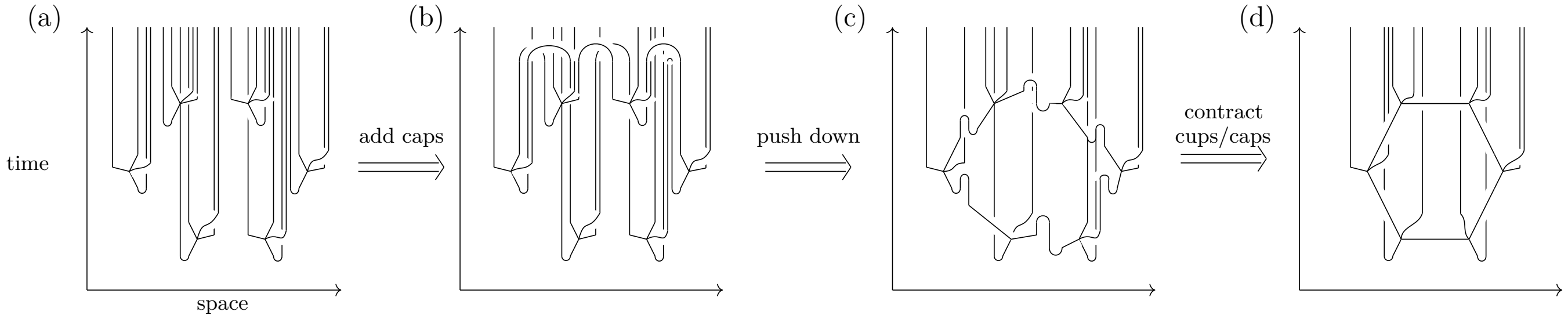}}
\caption{Schematic of the proof that $C_0[\rho]$ satisfies all the $B_p$ terms of the string-net Hamiltonian. (a) Sweeping a plane through the lattice and applying the splitting morphism associated to each vertex region as the line passes through that region, we get a crowded spacetime picture. (b) Reversing the edge disentanglers corresponds to adding caps to the anyons which correspond to two halves of the same lattice edge. (c) We then push down the caps, and cancel them with cups. (d) The spacetime lines connecting the anyons can be straightened, at the price of adding Frobenius-Schur indicators.}
\label{spacetime-pictures}
\end{figure}

We now check that the $B_p$ terms are satisfied. We imagine sweeping a one-dimensional horizontal slice through our lattice, starting from the bottom and going in time towards the top\footnote{Since we are on a sphere, we choose a point not on the lattice to remove, and perform a stereographic projection onto the plane. Our discussion about sweeping a horizontal slice then applies to this projected picture.}. At each time-step we apply the corresponding string operators at the vertices cut by the slice we are sweeping. Since these string operators are only creating and never fusing anyons, there are increasingly more anyons in the picture, resulting in a crowded spacetime picture as depicted in Fig.~\ref{spacetime-pictures}(a). When we map this state back through the process used to create $\rho$, we apply edge disentanglers. On the level of anyon diagramatics, this has the effect of adding caps onto neighboring vertices, as depicted in Fig.~\ref{spacetime-pictures}(b). Pushing down these caps, we get a cup-cap combination on every interior edge. These can all be straightened at the price of adding Frobenius-Schur indicators. Our convention for normalization is exactly the right convention to make all of these phases cancel, yielding a space-time picture equal to an unbent lattice.

Continuing, we consider the operator on the network of tubes which adds an anyon loop within a face. Filling in the face the loop can be passed around the bottom layer of the network of tubes, so the loop-insertion operator acts by the identity. On the level of anyon diagramatics, this corresponds to adding a loop within one of the regions in the space-time picture. The matrix elements of this loop-insertion operator are thus equal to the matrix elements of the $B_p$ operator, by the definition of the $B_p$ operator. Thus, $C_0[\rho]$ satisfies the $B_p$ terms.

\section{Characterizing $\rho_{\cC}^{\mathrm{mix}}$}
\label{universal-property}

In Section \ref{circuit-construction}, associated to any genuine topological state $\rho$ whose anyon content is some UMTC $\cC$, we constructed a channel $C_0$ such that $C_0[\rho]$ is a state in the Hilbert space of the enriched $\overline{\cC}$ string-net model of Ref. \cite[Remark 3.5]{green2024enriched}. Moreover, all of the steps we took are reversible in the sense that there is a channel $C_1$ such that $C_1[C_0[\rho]]=\rho$. In this section we argue that $C_0[\rho]$ is equal to the state $\rho^{\text{mix}}_\cC$ defined in Section \ref{defining-rhoC}.

We start the proof by considering the state on the network of tubes obtained at the end of Section \ref{tube-network}. We call this state $\rho^{\text{tube}}$, and it has a mixture of anyon sectors around all of the punctures in the tube network.

\begin{figure}
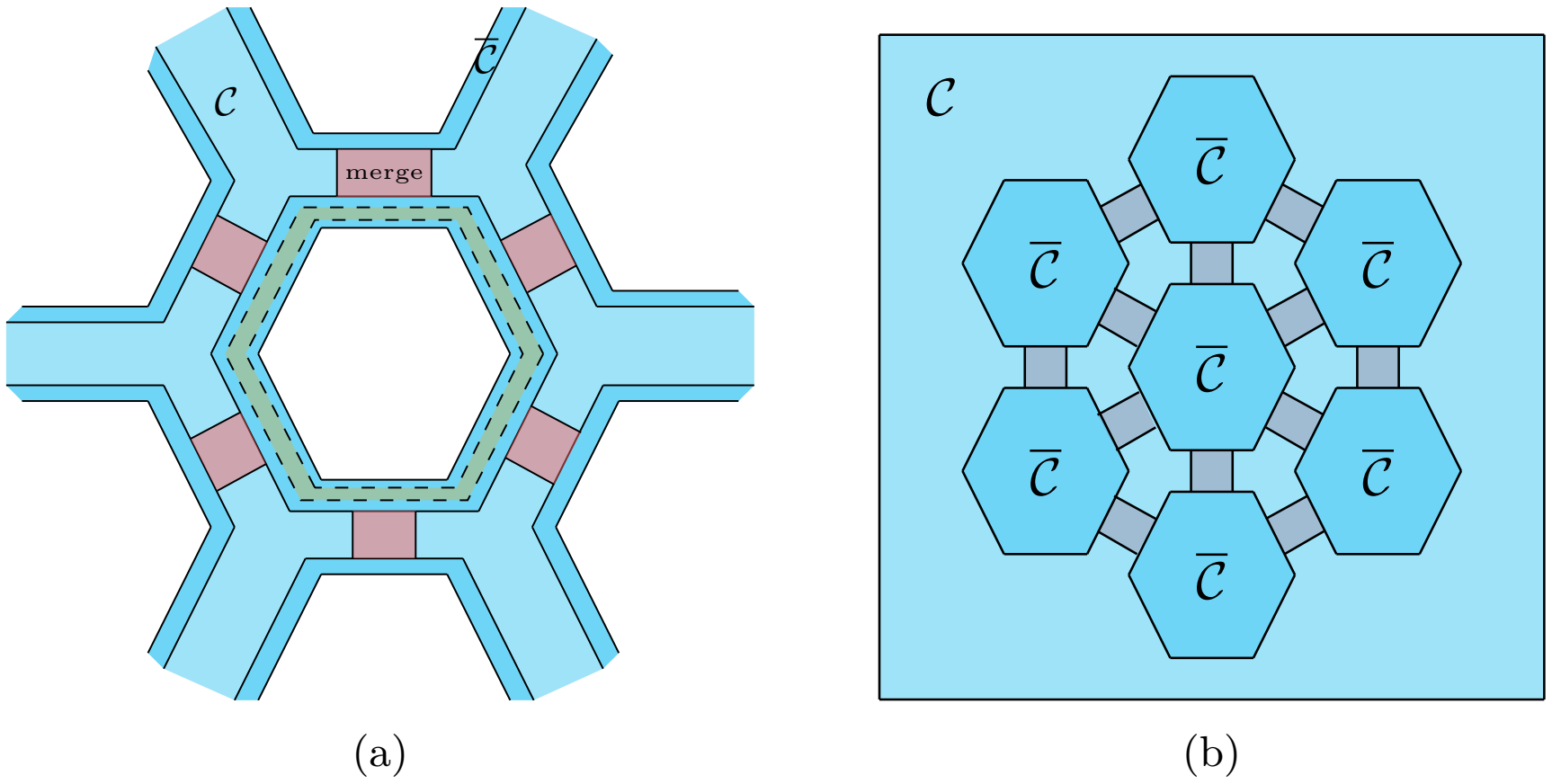

    \centering
    \begin{subfigure}[b]{0.32\linewidth}
        \centering
        \resizebox{\linewidth}{!}{\input{diagrams/merging-construction.tikz}} 
        \subcaption{}
    \end{subfigure}%
    \quad\quad
    \begin{subfigure}[b]{0.29\linewidth} 
        \centering
        \resizebox{\linewidth}{!}{\input{diagrams/new-merging-construction.tikz}}
        \subcaption{}
    \end{subfigure}
    
    \caption{
        (a) The construction of $\rho^{\text{tube}}$ is topologically equivalent to starting with a network of tubes with the top removed and then applying merging maps across the edges. The green annuli surrounding the holes can be factorized and filled, resulting in a bilayer system.
        (b) In the factorized bilayer picture, the construction of $\rho^{\text{tube}}$ can be interpreted as starting with disjoint patches of $\overline{\cC}$ topological order and connecting them with bridges.
    }
    \label{merging-patches}
\end{figure}

To characterize $\rho^{\text{tube}}$ within the information convex of the tube-network, we re-interpret its construction. Topologically, the construction of $\rho^{\text{tube}}$ was the same as starting with a network of tubes with the entire top removed, and then merging between opposite sides of the edges, as depicted in Fig.~\ref{merging-patches} (a). The holes in the tube network are in the vacuum sector by construction, and can be factorized into a layer of $\cC$ and a layer of $\overline{\cC}$ topological order using the factorization technique in Proposition \ref{annulus-factorization} and then applying the filling map of Proposition \ref{merging-A0}. After this factorization, the construction of $\rho^{\text{tube}}$ can be interpreted as a process which begins with a state in the $\cC$ topological order, nucleates patches of $\overline{\cC}$ above it, and then merges the patches of $\overline{\cC}$ with merging maps. This alternate picture is shown in Fig.~\ref{merging-patches} (b).

Since we characterized $\rho^{\text{tube}}$ in terms of repeated merging, our key tool is to use Proposition \ref{splitting-regions} to compute how genuine topological states behave under merging\footnote{In the usual entanglement bootstrap, the structure of merged states is obtained using maximum-entropy arguments \cite{shi2020fusion}. In our setting where A1' is used instead of A1, these arguments are not available for us. This motivates the proof structure of Proposition \ref{splitting-regions}.}.

\begin{figure}[htbp]
\centering
\resizebox{0.33\linewidth}{!}{\input{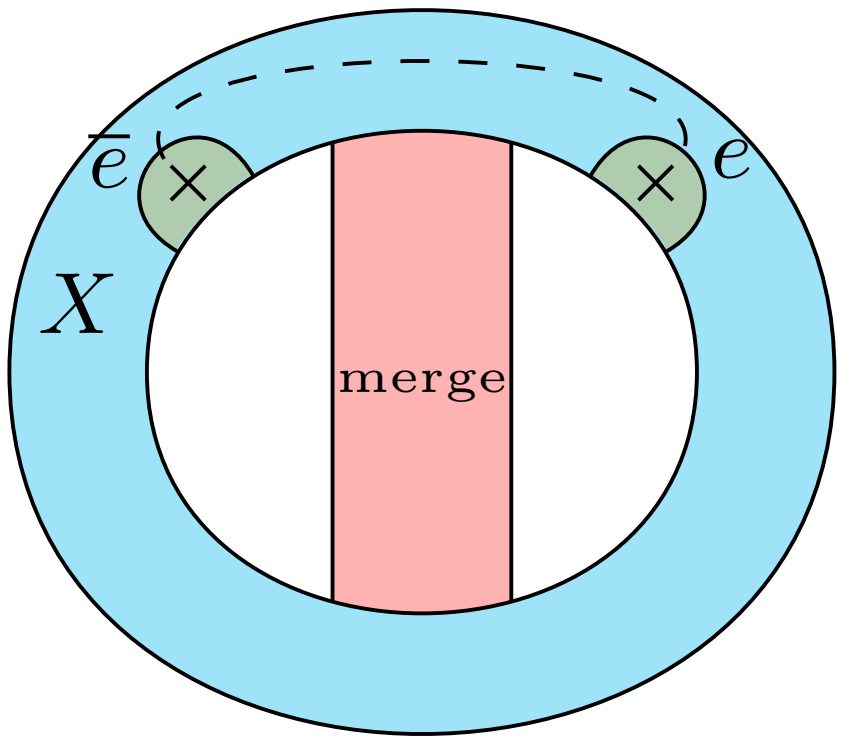}}
\caption{The merging map in Proposition~\ref{splitting-regions} adds the red strip to the annulus $X$ to give the two-holed disk $Y$. The dashed line shows a string operator creating an $(\overline{e},e)$ pair away from the merging region.}
\label{general-nubbins}
\end{figure}

\begin{prop}\label{splitting-regions} Let $\rho$ be a genuine topological state. Let $c$ be an anyon type of $\rho$, and let $\rho_{X}^{(c)}$ be the information convex state on an annulus $X$ corresponding to $c$. Let $Y$ be the region obtained by applying a merging map to split the hole of $X$ into two, as in Fig.~\ref{general-nubbins}, and let $\sigma_Y$ be the state obtained by applying the merging map of Proposition \ref{merging-A1'} to $\rho_{X}^{(c)}$. So,

\begin{equation}
    \sigma_Y = \frac{1}{\cD^2}\sum_{a,b\in \cL}\frac{d_a d_b N^{ab}_c}{d_c}\rho_{V^{ab}_c}^{\mathrm{max}}.
\end{equation}
\end{prop}
\begin{proof} Our proof makes use of the category $\cC\boxtimes\cC^{\mathrm{op}}$. While $\cC$ is the appropriate category for reasoning about pure anyonic states, $\cC\boxtimes \cC^{\mathrm{op}}$ can be appropriate for reasoning about mixed states. We use this category so that we can cite a relevant abstract categorical result (\cite[Lemma~1]{penneysAlgebrasModulesPlanarAlgebras}).

Consider the diagonal object 

\begin{equation}\label{bimodule-diagonal}
\Delta=\bigoplus_{c\in\cL}c\boxtimes c
\quad\text{in}\quad\cC\boxtimes\cC^{\mathrm{op}}.
\end{equation}

We relate categorical morphisms in $\cC\boxtimes\cC^{\mathrm{op}}$ to mixed states via the the identification

\begin{equation}\label{bimodule-state-dictionary}
\begin{aligned}
\Hom_{\cC\boxtimes\cC^{\mathrm{op}}}(c\boxtimes c,\Delta^{\otimes n})
&\cong\bigoplus_{a_1,\ldots,a_n\in\cL}\bL(V^{a_1\cdots a_n}_c),\\
\eta\boxtimes\xi^\dagger&\longleftrightarrow\ket{\eta}\bra{\xi},
\end{aligned}
\end{equation}

where $\eta,\xi:c\to a_1\otimes\cdots\otimes a_n$. The positive operators of total trace one the right hand side of equation \eqref{bimodule-state-dictionary} can, in turn, be interpreted as information convex states on an $n$-holed region with total charge $c$ by Proposition~\ref{Hilbert-space-theorem}.

Morphisms $f:\Delta^{\otimes n}\to\Delta^{\otimes m}$ induce actions in the hom-spaces of equation~\eqref{bimodule-state-dictionary}, by post-composition, $x\mapsto f\circ x$. Thus, we think of such morphisms $f$ as super-operators. In particular, the merging and splitting channels induce morphisms $M:\Delta \otimes \Delta \to \Delta$ and $S:\Delta \to \Delta\otimes \Delta$. In this language, our task is to show that the splitting morphism $S$ is equal to $N$, where $N:\Delta\to\Delta\otimes \Delta$ is the morphism defined by

\begin{equation}
N\circ
\Ket{\,\shortcline\,}\!
\Bra{\,\shortcline\,}
=\frac{1}{\cD^2}
\sum_{\substack{a,b\in\cL\\ \eta:c\to a\otimes b}}
\frac{d_a d_b}{d_c}
\Ket{\,\input{diagrams/triangle-mult.tikz}\,}\!
 \Bra{\,\input{diagrams/triangle-mult.tikz}\,}.
\end{equation}

The insight to observe is that $\Delta$ admits the structure of {\em connected seperarable Frobenius algebra}, whose multiplication is $M$ and whose comultiplication is $N$. We refer to \cite{penneysAlgebrasModulesPlanarAlgebras} for an introduction to Frobenius algebra. In particular, \cite[Lemma~1]{penneysAlgebrasModulesPlanarAlgebras} says that the comultiplication is uniquely specified by the fact that $MN=\id$, and the fact that it is a morphism of bimodules. As such, the proof reduces to showing that $S$ satisfies $MS=\id$, and the bimodule identity. The bimodule identity is stated below, along a diagramatic aid (we read the diagrams from bottom to top, with each line denoting $\Delta$, $\circ$ denoting $M$, and $\bullet$ denoting $S$):

\begin{equation}\label{bimodule-identities}
\begin{array}{ccccc}
\vcenter{\hbox{\input{diagrams/bimodule-TM.tikz}}}
& = & \vcenter{\hbox{\input{diagrams/bimodule-left.tikz}}}
& = & \vcenter{\hbox{\input{diagrams/bimodule-right.tikz}}} \\
\noalign{\vskip 4pt}
\mathmakebox[7em]{SM}
& = & (\id\otimes M)(S\otimes\id)
& = & (M\otimes\id)(\id\otimes S).
\end{array}
\end{equation}

This bimodule equation Eq.~\eqref{bimodule-identities} is demonstrated by constructing a commutative diagram on the level states. In Fig.~\ref{bimodule-square}, we show a procedure where two parallel bridges $L,K$ are added and removed in different orders. The horizontal maps construct the bridge $L$, and its vertical maps trace out the bridge $K$. These operations have disjoint supports, so the operations commute on every input state. Allowing spectator holes gives equality of the induced maps on $\Hom(c\boxtimes c,\Delta^{\otimes n})$ for all $c$ and $n\geq2$. These Hom-spaces suffice to detect the equality of the morphisms. Reflecting the picture gives the other bimodule identity. Hence $S=N$, as required.

\begin{figure}[htbp]
\centering
\input{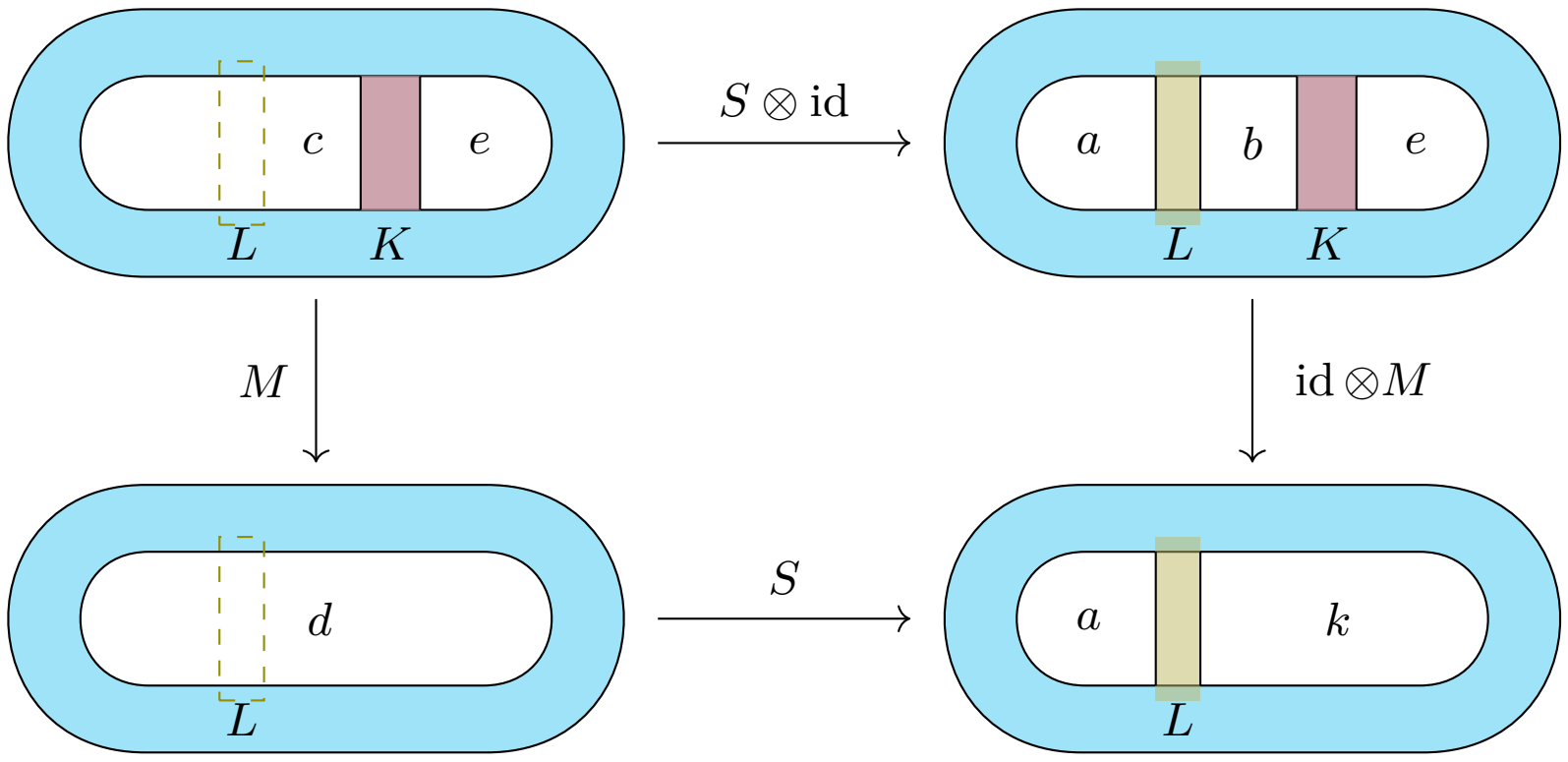}
\caption{The state-level diagram for the bimodule identity needed to prove Proposition~\ref{splitting-regions}. Horizontal arrows construct the green bridge $L$, and vertical arrows remove the red bridge $K$. The upper-right route gives $(\id\otimes M)(S\otimes\id)$, while the lower-left route gives $SM$. Locality makes the two routes equal.}
\label{bimodule-square}
\end{figure}

\end{proof}

We now use Proposition \ref{splitting-regions} to complete the proof that $C_0[\rho]=\rho_{\cC}^{\text{mix}}$. We recall that $\rho^{\text{tube}}$ was characterized as a repeated application of merging maps. Repeatedly applying the merging maps starting from a vacuum annulus\footnote{To see more clearly why this is the right picture, we revisit the merging process from Fig.~\ref{merging-patches} (b). The merging maps can be applied first to connect all of the patches into a spanning tree, then can be applied once more to make an annulus, and then applied again to repeatedly cut the individual annuli into pairs of annuli.}, and using Proposition \ref{splitting-regions} yields

\begin{equation}
\label{n-hole-mult-tube}
\rho^{\text{tube}}=\frac{1}{\cD^{2n-2}}\sum_{a_1\ldots a_n\in \overline{\cC}}d_{a_1}\cdots d_{a_n}N^{a_1\ldots a_n}_{\bone}\rho_{V^{a_1\ldots a_n}_{\bone}}^{\text{max}},
\end{equation}
where $\rho_{V^{a_1\ldots a_n}_{\bone}}^{\text{max}}$ is the maximally mixed state in the fusion space $V^{a_1\ldots a_n}_{\bone}$ within the information convex of the punctured network of tubes. Comparing with Eq.~\eqref{n-hole-mult}, we thus find that it suffices to show that the information convex of the tube network maps to the information convex of the string-net in such a way that the $\overline{\cC}$ anyons of the tube network map to the $\overline{\cC}$ anyons of the string-net. Section \ref{mapping-to-diagramatics} guarantees that when we map $\rho^{\text{tube}}$ to the string-net, the state we get only violates the $C_v$ terms of the string-net Hamiltonian, and in \cite[Remark 3.5]{green2024enriched} it was shown that excitations of the $C_v$ Hamiltonian terms correspond exactly to the $\overline{\cC}$ anyons in the string-net. We thus conclude the overall result that $C_0[\rho]=\rho_{\cC}^{\text{mix}}$.

\section{Dilation of channels}
\label{dilation}

We are now ready to conclude the proof of Theorem \ref{main-result}. For any pair of states $\rho$, $\rho'$ with the same anyon content $\cC$, there exist constant-depth circuits of local channels $C_0$, $C_1'$ such that $C_0[\rho]=\rho_{\cC}^{\text{mix}}$, $C_1'[\rho_{\cC}^{\text{mix}}]=\rho'$. Defining $C=C_1'\circ C_0$, we thus find a channel with the property $C[\rho]=\rho'$. We now dilate this channel. It is important in this dilation to use the fact that the channel is a constant-depth circuit of local channels. This means that the channels can be dilated one-by-one, so the ancillary spaces are arranged into a lattice with geometry. This dilation process implies the existence of a constant-depth unitary circuit $U$, local with respect to the geometry of the newly-constructed lattice, and a product state $\ket{0}\bra{0}$ such that

\begin{equation}
    U(\rho\otimes \ket{0}\bra{0})U^{\dagger}=\rho'\otimes \tau
\end{equation}

for some state $\tau$. The reason this dilation process results in a product state is because $\rho'$ is pure, which is guaranteed by the axioms A0, A1' on the sphere \cite{kim2026upcoming}.

We now argue that $\tau$ satisfies axioms A0 and A1'. The first step is to use the following lemma:

\begin{lem}\label{layer-axioms} If $\sigma$, $\sigma'$ are 2D many-body states, then $\sigma\otimes \sigma'$ is a genuine topological state if and only if $\sigma$ and $\sigma'$ are both individually genuine topological states.
\end{lem}
\begin{proof}
If $\sigma$ and $\sigma'$ both are genuine topological states then $\sigma\otimes \sigma'$ is a genuine topological state, by taking the tensor product of the recovery maps. We now show the other direction, assuming $\sigma \otimes \sigma'$ is a genuine topological state. First we show $\sigma$ and $\sigma'$ both satisfy A0.  Consider a region BC as in Fig.~\ref{axioms}(a). We denote regions on the second layer with primed letters.
We know that $\sigma_{AC}\otimes \sigma'_{A'C'}=(\sigma_{A}\otimes \sigma'_{A'})\otimes (\sigma_C\otimes \sigma'_{C'})$ since $\sigma\otimes \sigma'$ satisfies A0. Tracing out the degrees of freedom on which $\sigma'$ lives, we get $\sigma_{AC}=\sigma_{A}\otimes \sigma_{C}$ so $\sigma$ satisfies axiom A0.  The claim for $\sigma'$ follows by symmetry.

We now verify that $\sigma$ and $\sigma'$ both satisfy A1'. We consider a region BCDE as in Fig.~\ref{axioms}(b). 
We define a recovery channel $R_{BE\to BC}[\rho_{BE}] = \tr_{B'C'} R_{BB'EE'\to BB'CC'}[\rho_{BE} \otimes \sigma'_{B'E'}]$, where $ R_{BB'EE'\to BB'CC'}$ is the recovery map that exists by the assumption of A1' on $\sigma \otimes \sigma'$. Then for any extension $\sigma_{ABE}$ of $\sigma_{BE}$, $R_{BE \to BC}[\sigma_{ABE}] = \sigma_{ABC}$, as desired. By a symmetric argument $\sigma'$ satisfies A1' as well.
\end{proof}
Since $\rho$ is a genuine topological state, $\rho'\otimes \tau=U(\rho\otimes \ket{0}\bra{0})U^{\dagger}$ is a genuine topological state as well. Thus, $\tau$ is a genuine topological state by Lemma \ref{layer-axioms}.

It remains to show that $\tau$ is invertible. We do this by comparing the number of anyon types between $\rho$ and $\rho'\otimes \tau$. We know that the number of anyon types of $\rho'\otimes \tau$ is the product of the number of anyon types of $\rho'$ and $\tau$. Since $\rho$ and $\rho'$ have the same number of anyon types, $\tau$ must have a unique anyon type---the vacuum sector. So, $\tau$ has a trivial anyon theory. We thus conclude that $\tau$ is invertible by Proposition \ref{invertible-trivial}. This completes the overall proof of Theorem \ref{main-result}.

\begin{lem}\label{merging-A0} Let $\rho_{ABC}=\ket{\psi}_{ABC}\bra{\psi}_{ABC}$ be a pure state on a tripartite Hilbert space. The state $\rho_{ABC}$ satisfies $\rho_{AC}=\rho_{A}\otimes \rho_{C}$ if and only if there exists a channel $R_{B\to BC}:\bL(\cH_{B})\to \bL(\cH_{BC})$ such that 

\begin{equation}
    R_{B\to BC}[\rho_{AB}]=\rho_{ABC}
\end{equation}
\end{lem}
\begin{proof} We begin by considering under what conditions such a recovery map exists. The recovery map $R_{B\to BC}$ exists if and only if the conditional mutual information vanishes \cite{hayden2004structure},

\begin{equation}
    I(A:C| B)_\rho = S(AB)_\rho + S(BC)_\rho -S(ABC)_\rho-S(B)_\rho  = 0
\end{equation}

Since $\rho_{ABC}$ is pure, $I(A:C|B)=S_{A}+S_{C}-S_{AC}$ is equal to the mutual information between $A$ and $C$. A bipartite state is a product state if and only if its mutual information vanishes, and thus $I(A:C|B)=0$ if and only if $\rho_{AC}=\rho_A\otimes \rho_C$, as desired.

\end{proof}

\begin{figure}
\resizebox{0.3\linewidth}{!}{\input{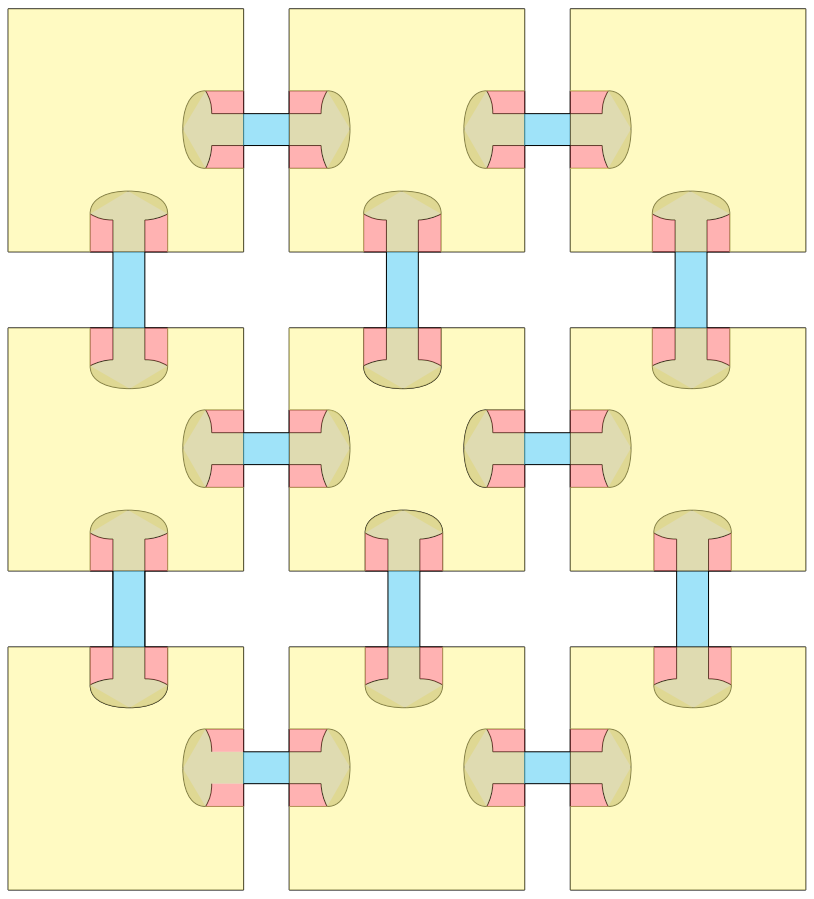}}
\caption{The process of creating a state with no anyons using a constant-depth circuit of local channels. First we nucleate patches of the topological phase, then we connect the patches using Proposition \ref{merging-A1'}, and then we fill in the holes using the fact that the information convex of the annulus has no non-trivial sectors.}
\label{Dan's-process-part-1}
\end{figure}

\begin{prop}\label{invertible-trivial} A 2D state $\tau$ is invertible if and only if it is a genuine topological state with a trivial anyon theory.
\end{prop}
\begin{proof}

To show that every invertible state $\tau$ is a genuine topological state, we consider the defining identity $U(\tau\otimes \tau')U^\dagger = \ket{0}\bra{0}$ for the complementary state $\tau'$. This identity shows that $\tau\otimes \tau'$ is a genuine topological state, and Lemma \ref{layer-axioms} thus says that $\tau$ is a genuine topological state. Counting the number of anyon types on both sides shows that the anyon theory of $\tau$ is trivial.

To show the other direction, we consider a genuine topological state $\tau$ with trivial anyon theory and prove that $\tau$ is invertible. To do this we construct a constant-depth circuit of local channels connecting the product state to $\tau$, illustrated in Fig.~\ref{Dan's-process-part-1}. This circuit is constructed as follows. First, small bubbles of the phase are nucleated in $O(1)$-size patches. This can be done with local channels since the patches are $O(1)$-size. Then, adjacent patches are connected using the merging property of Proposition \ref{merging-A1'}. The resulting state is now a network of connected squares. The empty patches have bounding annuli. The states reduced to these bounding annuli all look locally like $\tau$, and since the information convex of the annulus is trivial for $\tau$, the reduced states must look globally like $\tau$. Thus, they can be filled by a local channel by the reformulation of axiom A0 in Lemma \ref{merging-A0}.

The above procedure demonstrates that $\tau$ can be prepared by a constant-depth circuit of local channels. Dilating these channels gives a unitary circuit connecting $\tau\otimes \tau'$ and the product state for some $\tau'$, which is the definition of an invertible state. So, $\tau$ is invertible, as desired.
\end{proof}

\section{Proof of Theorem \ref{secondary-theorem}}
\label{secondary-thrm-proof}

In this section, we prove Theorem \ref{secondary-theorem}. Theorem \ref{secondary-theorem} asserts that if $\rho,\tau$ are genuine topological states on the sphere such that $\rho$ and $\rho\otimes \tau$ are related by a stacking with a product state and then applying a constant-depth local unitary circuit, then $\tau$ is related to a product state in the same fashion. A key step in our proof is to use the main theorem of Ref. \cite{kim2024classifying}, which asserts that any state with gappable boundary can be mapped to a string-net. The setup of Ref. \cite{kim2024classifying} is subtly different from ours since they assume a stronger version of the A1' axiom, though their argument goes through without any problems if their axiom is weakened to our version of A1'.

We now begin our proof. We define a state $\overline{\rho}$ by choosing a basis for each on-site Hilbert space, and then taking the complex conjugate of all the coefficients of $\rho$ with respect to that basis. Since any two choices of local basis differ by a depth-1 local unitary circuit, any two choices of $\overline{\rho}$ differ by a depth-1 local unitary circuit. By symmetry, $\overline{\rho}$ is a genuine topological state and the UMTC associated to it is the complex conjugate UMTC $\cC^{\text{conj}}$ of the UMTC $\cC$ associated to $\rho$. The complex conjugate UMTC $\cC^{\text{conj}}$ is defined by acting on $\cC$ by the Galois action which complex conjugates its $\mathbb{C}$-linear structure \cite{muger2000galois}.

Now, it is a standard fact that there is an equivalence of categories between the complex conjugate and the reversed braiding, $\cC^{\text{conj}}\cong \overline{\cC}$, and that this equivalence is given by taking duals. This is an algebraic realization of CPT symmetry. So, the anyons in $\overline{\rho}\otimes \rho$ are equivalent to $\overline{\cC}\otimes \cC \cong \cZ(\cC)$. We now consider the string-net state $\rho^{SN}_{\cZ(\cC)}$ whose labels live in $\cC$, which also has $\cZ(\cC)$ anyons by the discussion in Section \ref{string-net-anyons}. Thus, by Theorem \ref{main-result}, there is a local unitary circuit connecting $\overline{\rho}\otimes \rho$ and $\rho^{SN}_{\cZ(\cC)}\otimes \tau'$ where $\tau'$ is some invertible state.

We now manipulate the situation as follows. We know that there is a circuit equivalence between $\rho\otimes \tau$ and $\rho$. Tensoring with $\overline{\rho}$, there is an equivalence between $\overline{\rho}\otimes \rho\otimes \tau$ and $\overline{\rho}\otimes \rho$. Going between $\overline{\rho}\otimes \rho$ and $\rho^{SN}_{\cZ(\cC)}\otimes \tau'$ gives an equivalence between $\rho^{SN}_{\cZ(\cC)}\otimes \tau'$ and $\rho^{SN}_{\cZ(\cC)}\otimes \tau'\otimes \tau$. Adding the dual state to $\tau'$ on both sides and canceling gives a circuit equivalence between $\rho^{SN}_{\cZ(\cC)}\otimes \tau$ and $\rho^{SN}_{\cZ(\cC)}$.

\begin{figure}
\resizebox{0.45\linewidth}{!}{\input{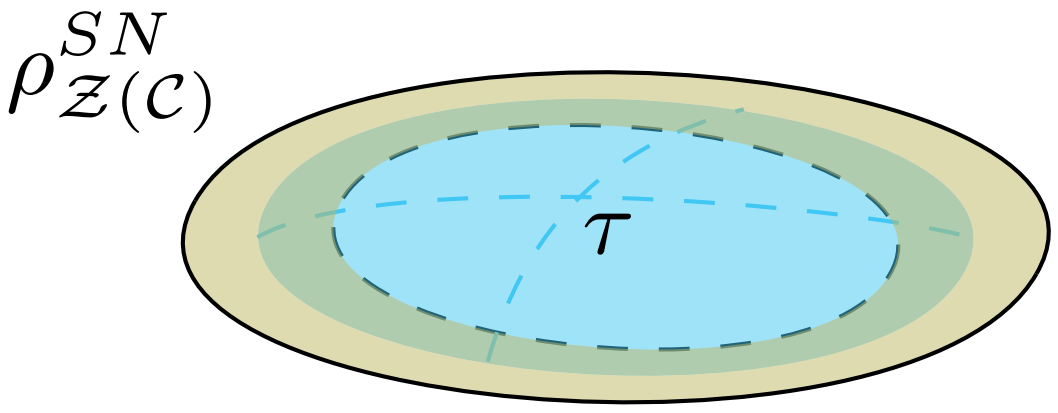}}
\caption{Whenever $\rho_{\cZ(\cC)}^{\text{SN}}\otimes \tau$ is connected by a circuit to $\rho_{\cZ(\cC)}^{\text{SN}}$, this implies that $\tau$ is circuit equivalent to a product state. To prove this, one uses the gapped boundary for $\rho_{\cZ(\cC)}^{\text{SN}}$ to construct a collar around the boundary of $\tau$, endowing $\tau$ with a gapped boundary. The result of Ref. \cite{kim2024classifying} is then used to show that $\tau$ is trivial.}
\label{theorem-2-fig}
\end{figure}

We now use the gapped boundary on $\rho^{SN}_{\cZ(\cC)}$ to construct a gapped boundary for $\tau$. By ``having a gapped boundary'', we mean that for every disk-like region $A$ there is a state on $A$ which looks like the reference state on the interior, and satisfies the entanglement bootstrap boundary axioms on the boundary \cite{shi2021entanglement}, and is a product state on the exterior of thedisk.

First, consider a disk-like region $A$ and a state with gapped boundary which looks on the interior like $\rho^{SN}_{\cZ(\cC)}$, which is possible since string-nets all admit gapped boundaries. Then, apply the stabilized local unitary circuit which goes from $\rho^{SN}_{\cZ(\cC)}$ to $\rho^{SN}_{\cZ(\cC)}\otimes \tau$. Since the boundary and bulk entanglement bootstrap axioms are both invariant under stabilized local unitary circuits, the resulting state also has gapped boundary, and looks like $\rho^{SN}_{\cZ(\cC)}\otimes \tau$ on the interior. Now, on the interior, we punch a large gapped-boundary hole in $\rho^{SN}_{\cZ(\cC)}$, so that the interior contains only $\tau$. Physically, this process has the effect of taking a disk of the state $\tau$ and adding an annular collar of $\rho^{SN}_{\cZ(\cC)}$ with gapped boundaries on both sides of the collar, as depicted in Fig.~\ref{theorem-2-fig}.

This collar region for $\tau$ is not in general a gapped boundary, in the sense of satisfying the boundary axioms \cite{shi2021entanglement}. Indeed, the domain wall axioms correspond to elementary (indecomposable) domain walls, but the fusion of domain walls will generically result in a composite domain wall. Considering a disk-like region which goes across the whole collar, choosing a sector of its information convex, and then projecting into that sector results in a state which looks locally indistinguishable but satisfies the boundary axioms. The A1' axiom around the boundary comes from the fact that each domain wall seperately satisfied A1'. The A0 axiom on disk overlapping both boundary components comes from applying a boundary version of the isomorphim theorem, mapping any such disk to the exact disk where the boundary projection was applied.

Thus, $\tau$ admits a gapped boundary on every disk-like region. By the main result of Ref. \cite{kim2024classifying}, $\tau$ can be mapped by a local unitary to a string-net state. The only string-net state with no anyons is the product state, so $\tau$ is equivalent to a product state. This completes the proof.

\section{Discussion and Applications}
\label{discussion}

\subsection{Chiral phases and the $E_8$ state}
\label{chiral-issues}

We now discuss applications of Theorem \ref{main-result} to {\em chiral} states---topological states with nonzero chiral central charge, or more generally topological states which do not admit a gapped boundary \cite{kaidi2022higher}. These states are of particular interest, since we already know from the main result of Ref. \cite{kim2024classifying} that any genuine topological state with gappable boundary is a string-net state. For such states we therefore already have more control, and have no need for Theorem \ref{main-result}.

This puts us in an awkward situation, however, since it is believed that there are no lattice models for chiral phases which exactly satisfy our axioms of a genuine topological state \cite{li2025strict}. Chiral phases are finite correlation length phenomena, and require small deviations from the axioms of a genuine topological state to be realized. We leave the development of such a robust formalism to future work, though we broadly expect the main argument for Theorems \ref{main-result} and \ref{secondary-theorem} to remain the same in this robust setting. This robustness is a sort of physical manifestation of Ocneanu rigidity \cite[Appendix E.6]{kitaev2006anyons}.

To see in practice why the main theorem is insufficient, we consider a toy application---giving a new construction of the $E_8$ invertible state \cite{kitaev2013classification}. To describe this new construction, we recall the standard construction. We begin with a Chern number $\nu=16$ spin liquid, which is a bosonization of sixteen copies of the $p+ip$ superconductor. By the sixteen-fold way, it has the same anyons as the toric code, and chiral central charge $c_-=8$ \cite{kitaev2006anyons}. The standard construction of the $E_8$ state is to introduce a condensation procedure to remove the toric code anyons, leaving an invertible state with $c_-=8$. To avoid needing to construct such an anyon condensation procedure, it would be desirable instead to know abstractly that the $\nu=16$ spin liquid is equal to the toric code stacked with some invertible state, and that this invertible state is unique up to a constant-depth stabilized local unitary circuit. The invertible state should have $c_-=8$, and can be taken as a definition of the $E_8$ state. This sort of situation is exactly where one would want to apply Theorems \ref{main-result} and \ref{secondary-theorem}! However, spin liquids have finite correlation length which prevents them from exactly satisfying the axioms A0 or A1' on any finite length scale, so we cannot apply our results directly.

\subsection{Classification of topological phases}
\label{classification-subsection}

We now discuss the implications of this work on the overall project of classifying topological phases of matter. At a first level, one should expect that the theorem as stated has quite little direct application towards the project of classifying phases because of the issues around chirality discussed in Section \ref{chiral-issues}.

Even if one believes robust versions of Theorems \ref{main-result} and \ref{secondary-theorem}, there are still more problems to be settled to obtain a full classification of topological states. A first issue is classifying invertible phases, where one expects the answer to be that they are all stacks of some number of layers of the $E_8$ state. A second issue is showing that every UMTC can be realized by some lattice model. There has been some work on the first problem by exploiting the extra homotopy-theoretic structure available in the space of invertible phases \cite{gaiotto2019symmetry, freed2021reflection}, and there has been work on the second problem via constructing lattice models, though even the most promising proposal requires infinite-dimensional on-site Hilbert spaces and assumptions on conformal boundary  conditions so is still not satisfactory for our formalism \cite{sopenko2023chiral}.

Once these steps have been completed, we can look at the space of topological phases realizing a given anyon theory. The group of invertible phases acts on this space by stacking, since stacking with an invertible state does not affect the anyon theory. One way of stating the main results of this paper is that this action of the group of invertible phases is transitive (Theorem \ref{main-result}) and faithful (Theorem \ref{secondary-theorem}). So, the space of topological phases realizing any given anyon theory is a $\bZ$-torsor.

As a set we thus believe that the space of topological phases is a disjoint union of $\bZ$-torsors, one for each UMTC. This does not mean, however, that we understand the space of all topological phases as a monoid under stacking. We clarify this issue as follows. On the physical level of rigor, we define the monoid $\cM$ whose elements are topological phases and whose binary operation is stacking. Conjecturally,

\begin{equation}\label{UMTC-conjecture}
    \cM\simeq\{\left. (\cC,c_-)\right| c(\cC)\equiv c_- \pmod{8}\}\subset \mathbf{UMTCs}\times \bQ
\end{equation}

where $c(\cC)$ is the chiral central charge modulo $8$ which can be extracted from the anomaly of the UMTC $\cC$, and $\mathbf{UMTCs}$ is the monoid whose elements are equivalence classes of UMTCs and whose binary operation is the Deligne tensor product. The conjectural $\bZ$-classification of invertible states and the existence of lattice models for all anyon theories imply the existence of a short exact sequence of monoids

\begin{equation}
\label{short-exact-sequence}
    0\to \bZ\to \cM \to \mathbf{UMTCs}\to 0.
\end{equation}

Equation~\eqref{UMTC-conjecture} gives a solution to this short exact sequence, but it does not logically follow from any version of Theorems \ref{main-result} and \ref{secondary-theorem}. It requires some additional insight, such as a robust theory of the chiral central charge. Studying different solutions to Eq.~\eqref{short-exact-sequence} amounts to studying the cohomology of the Witt group of modular categories \cite{davydov2010witt}.

\subsection{Regularity results}

Another application of this work is to prove some regularity results for topological phases. Suppose that $\rho$ is a genuine topological state on the sphere. Consider the state $\rho^{\theta}$ obtained from rotating $\rho$ around some axis of the sphere by an angle of $\theta$. Since the axioms of topological order are invariant under rotation, $\rho^{\theta}$ also satisfies axioms A0 and A1'. Additionally, since string operators rotate to other string operators and braiding phases are invariant under global rotation, it is straightforward to verify that the anyon theory associated to $\rho^{\theta}$ is equivalent to the anyon theory associated to $\rho$. So, from Theorem \ref{main-result} there exists a product state $\ket{0}\bra{0}$, an invertible state $\tau$, and a constant-depth local unitary circuit $U$ such that

\begin{equation}
    U (\rho^\theta \otimes \ket{0}\bra{0}) U^\dagger = \rho\otimes \tau.
\end{equation}

Notably, the depth of the circuit does not depend on the angle $\theta$ or the radius of the sphere. Similarly, we can show that any two states related by translations or scaling must be related by a stabilized constant-depth local unitary circuit, up to stacking with an invertible state.

With a theory of the chiral central charge, we would be able to prove that $\tau$ is trivial by comparing the chiral central charges of both sides of this equation. However, just using the results in this paper, we do not have control over $\tau$.

\subsection{States on the plane}
\label{states-on-the-plane}

Our main result is stated only genuine topological states on the sphere. A similar result is true for genuine topological states on the plane, though one needs to modify the statement slightly to account for the boundary. The proofs of the statements on the plane are largely identical to the proof of Theorems \ref{main-result} and \ref{secondary-theorem}.

\begin{defn} We call a state $\tau$ on the disk $D$ {\em invertible} if there exists another state $\tau'$, a product state $\ket{0}\bra{0}$, and a constant-depth circuit of unitaries $U$ such that

\begin{equation}
\tr_{D\setminus D^{-}}(U (\tau\otimes \tau')U^{\dagger})=\tr_{D\setminus D^-}(\ket{0}\bra{0}),
\end{equation}
where $D^-$ is the interior of $D$.
\end{defn}

\begin{thrm} Let $\rho$, $\rho'$ be genuine topological states on a large disk $D$. Suppose further that $\rho$, $\rho'$ have the same anyon content, as defined in Appendix \ref{UMTC-extraction}. There exists an invertible genuine topological state $\tau$, a product state $\ket{0}\bra{0}$, and a constant-depth circuit of local unitaries $U$ such that

\begin{equation}\label{main-eq-disk}
    \tr_{D \setminus D^- }(U(\rho \otimes \ket{0}\bra{0})U^\dagger) =  \tr_{D \setminus D^- }(\rho'\otimes \tau)
\end{equation}

Moreover, if $\tau$, $\tau'$ are any two states satisfying Eq.~\eqref{main-eq-disk}, then there is a product state $\ket{0'}\bra{0'}$ and a constant-depth local unitary circuit $V$ such that

\begin{equation}
     \tr_{D \setminus D^- }(V(\tau \otimes \ket{0'}\bra{0'})V^\dagger) =  \tr_{D \setminus D^- }(\tau').
\end{equation}
\end{thrm}

\subsection{The anyon content of string-nets}
\label{string-net-anyons}

A delicate issue related to the subject of this article is the anyon content of string-nets. It is a folklore result that the anyon content of the string-net whose input unitary fusion category is $\cC$ is given by $\cZ(\cC)$.

There are several arguments supporting this claim. A first argument uses TQFT, where a relation is demonstrated between string-nets and the Turaev-Viro TQFT with input $\cC$ \cite{koenig2010quantum}, which in turn is known to be equivalent to the Reshetikhin-Turaev TQFT with input $\cZ(\cC)$ \cite{kirillov2010turaev}. Another argument is in terms of the tube algebra $\text{Tube}(\cC)$, a certain local algebra of symmetries of string-nets which can act on the excitations of $\cC$ string-nets \cite{kawagoe2024levin}. These arguments can be used to show that the number of anyon types of the $\cC$ string-net is equal to the number of anyon types of $\cZ(\cC)$, but they are not sufficient to form a rigorous argument for why the full categorical structure of a $\cC$ string net is equal to $\cZ(\cC)$. Deriving such a result would likely involve an explicit calculation using the string-net string operators \cite{levin2005string, green2024enriched}. Another argument is in terms of relating bulk anyons to half-braiding of boundary defects, which can recover associativity and braiding statistics but requires more work on gapped boundaries to formalize in our context \cite{fuchs2013bicategories}.

The mapping to string-nets procedure introduced in Sections \ref{flattening-the-state} and \ref{mapping-to-diagramatics} of this paper allows us to compute the anyon content of string-nets in some restricted circumstances. Namely, we can prove that the string-net $\rho_{\cZ(\cC)}^{\text{SN}}$ whose input is a UMTC $\cC$ hosts $\cZ(\cC) \cong \cC\boxtimes \overline{\cC}$ anyons whenever there exists a state $\rho$ whose anyons are described by $\cC$. The proof is as follows. Consider the ground state of the string-net model in Ref. \cite[Remark 3.5]{green2024enriched}. By mapping through the reverse of the processes in Sections \ref{flattening-the-state} and \ref{mapping-to-diagramatics}, we get a state on the tube network with no excitations at any of its punctures. By factorizing the tube network as in Fig.~\ref{merging-patches}, we can overall conclude a mapping between $\rho_{\cZ(\cC)}^{\text{SN}}$ and a bilayer system whose bottom layer is described by the $\cC$ anyon theory and whose top layer is described by $\overline{\cC}$ anyons. As such, since anyon content is invariant under finite-depth local unitaries, $\rho_{\cZ(\cC)}^{\text{SN}}$ has $\cC\boxtimes \overline{\cC}$ anyons.

\section*{Acknowledgments}

This work was supported in part by the Simons Foundation under grant 376205 and by the Institute of Quantum Information and Matter, an NSF Physics Frontiers Center (NSF Grant PHY-2317110). MM thanks David Penneys for highlighting the subtleties around the non-zero zig-zag, and pointing us towards \cite{etingof2024rigidity}. IK acknowledges support from NSF under award number PHY-2337931 and Sloan Research Fellowship.

The main results of this paper were obtained during and before 2025, without use of LLMs. Some of the presentation is influenced by later discussion with AI assistants.

\bibliography{references}

\appendix

\section{Extracting the bulk UMTC}
\label{UMTC-extraction}

In this appendix we extract the unitary modular tensor category (UMTC) associated to the bulk anyons of any given genuine topological state $\rho$. The basic idea of associating a tensor category to a lattice model with anyons was proposed in Ref.~\cite{kitaev2006anyons}.  The tools we use are inspired by the definition of fusion rules in Ref.~\cite{shi2019seeing, shi2020fusion, shi2021entanglement} and the definition of $F$-symbols and $R$-symbols in Ref.~\cite{kawagoe2020microscopic}.  In Ref.~\cite{kim2024classifying} these ideas were combined to define a fusion category of boundary anyons, for a theory with gapped boundary.  Here we demonstrate a related procedure for extracting the UMTC of bulk anyons.  The modularity is shown using an idea from Ref.~\cite{shi2020verlinde}.

Our construction produces ``skeletal data'' for the tensor category. That is, it extracts the fusion rules, $F$-symbols, and $R$-symbols. The construction involves some arbitrary choices, but we show that these choices only affect the skeletal data up to gauge transformation. References \cite{yamagami2002polygonal,davidovich2013arithmetic} show that gauge-equivalence classes of $F$-symbols and $R$-symbols correspond naturally to equivalence classes of UMTCs. Therefore, our construction gives a valid procedure for extracting a UMTC from a genuine topological state. Notably, to get the rigidity of the category we use the main theorem  of Ref. \cite{etingof2024rigidity} which asserts that any finite braided semisimple tensor category that has duals on the level of fusion rules is automatically rigid.

The UMTC associated to a genuine topological state is invariant under several natural classes of operations. In particular, it is invariant under stabilization with product states as well as the application of constant-depth local unitary circuits.

The reverse extendibility used in the extraction procedure follows from local extendibility at a larger scale \cite[Section~9]{kim2026upcoming}. Our construction uses the results and framework from Ref. \cite{kim2026upcoming} for working with states that satisfy A0+A1'. In particular, we liberally use the {\em extension of axioms} property demonstrated in that work, which shows that the A0 and A1' recovery maps hold on arbitrarily large length scales, even though the axioms are only imposed on $O(1)$-size regions.

\subsection{Anyon types and fusion rules}

\subsubsection{The information convex}

Our procedure for defining anyon types and fusion rules associated to a genuine topological state $\rho$ is based on the information convex, as proposed in Ref. \cite{shi2019seeing}. Given a region $X$ on the plane, we define the information convex set $\Sigma(X)$ associated to the region $X$ as follows. We say that a density matrix $\sigma$ locally agrees with $\rho$ if their reduced density matrices are equal on all $O(1)$-sized balls. Elements of $\Sigma(X)$ are defined to be density matrices $\sigma_X$ on $X$ which come from reducing a density matrix $\sigma_{X^+}$ on an enlarged region $X^+$, such that $\sigma_{X^+}$ locally agrees with $\rho_{X^+}$:

\begin{equation}
    \Sigma(X)=\left\{\left. \sigma_X \right| \sigma_{X}=\tr_{X^+ \setminus X}(\sigma_{X^+}), \sigma_{X^+} \text{ locally agrees with  } \rho_{X^+}\right\}
\end{equation}

\begin{figure}
\resizebox{0.9\linewidth}{!}{\input{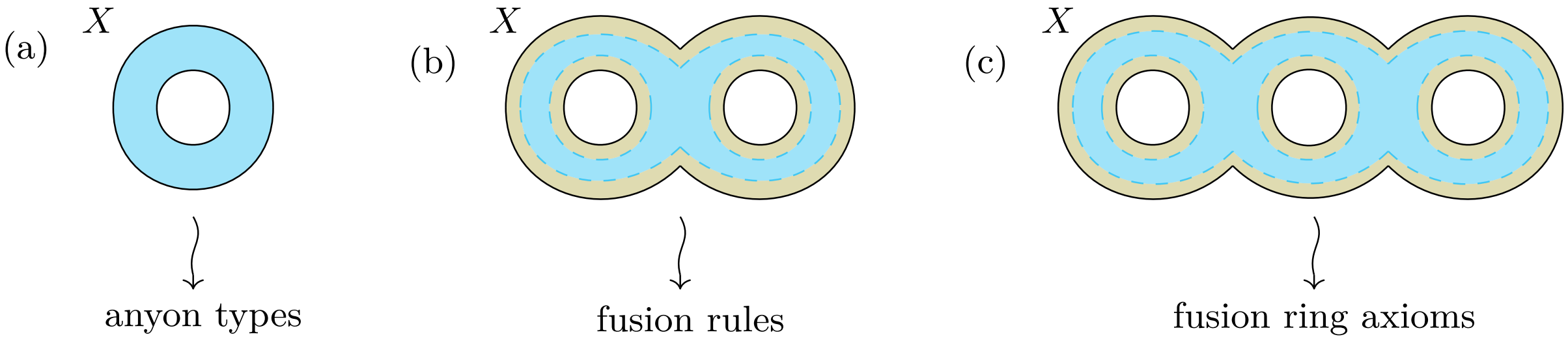}}
\caption{(a) The anyon types of a genuine topological state are extracted by considering the extreme points on the information convex set $\Sigma(X)$ of an annulus. (b) The fusion rules are extracted by considering the information convex of a two-holed annulus. (c) The associativity of the fusion rules is proved by considering the information convex of a three-holed annulus.}
\label{information-convex}
\end{figure}

The information convex is always a convex set. An important result about the information convex is that the information convex sets associated to topologically equivalent regions are equivalent as convex sets. Here, we call two regions topologically equivalent if they can be smoothly connected within the ambient space by a path of homeomorphic regions. This is known as the {\em isomorphism theorem} for information convex sets:

\begin{prop}[\cite{kim2026upcoming, shi2020fusion}]\label{isomorphism-theorem}
Let $X$ and $X'$ be regions. If there is a path of topologically equivalent regions beginning at $X$ and ending at $X'$, then $\Sigma(X)$ and $\Sigma(X')$ are equivalent as convex sets. Moreover, this equivalence is given by any channel $R_{X\to X'}$ which is composed of a series of recovery maps which deform $X$ to $X'$ along the sequence of regions. 
\end{prop}

\subsubsection{Anyon types}

\begin{figure}
\resizebox{0.48\linewidth}{!}{\input{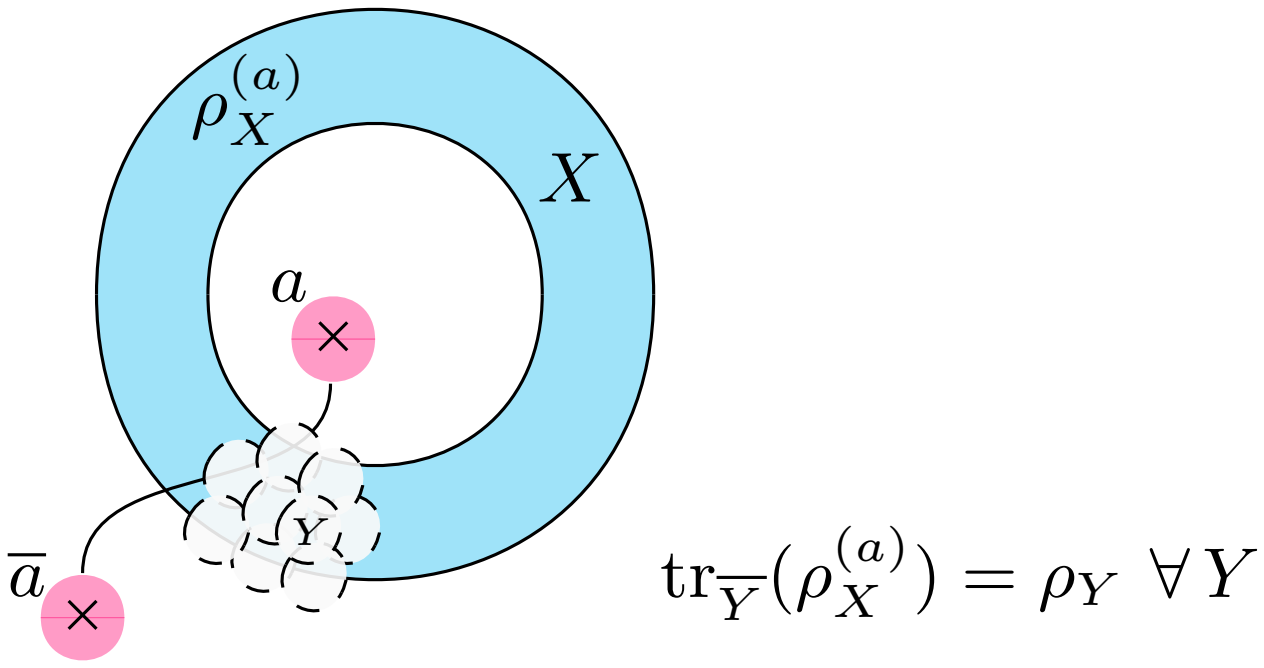}}
\caption{In the heuristic notion of topological order, given any annulus $X$ and anyon type $a$ one can apply a string operator to a topological ground state $\rho$ which creates an anyon of type $a$ in the interior of $X$. Since the string operator only creates excitations at its endpoints, the state $\rho_{X}^{(a)}$ looks like $\rho$ on all balls away from the anyon. Thus, the state $\rho_{X}^{(a)}$ satisfies the condition to be in the information convex $\Sigma(X)$. Moreover, the fact that anyons are primitive and cannot be decomposed further into sub-particles corresponds to $\rho_{X}^{(a)}$ being an extreme point in $\Sigma(X)$. Conversely, given a genuine topological state $\rho$ and an extreme point $\rho_{X}^{(a)}$ in the information convex $\Sigma(X)$ of the annulus, in Section \ref{anyon-diagramatic-language} we construct a consistent family of string operators associated to $\rho_{X}^{(a)}$ such that applying these string operators to $\rho$ gives $\rho_{X}^{(a)}$ on $X$.}
\label{anyon-definition}
\end{figure}

We now use the information convex of the annulus to define anyon types. The strategy is described in Fig.~\ref{anyon-definition}. Heuristically, given each anyon type $a$ one can imagine defining an extreme point $\rho_{X}^{(a)}$ in the information convex $\Sigma(X)$ of the annulus $X$ by using the corresponding string operator to create an anyon in the center of the annulus. We therefore {\em define} anyon types to be extreme points in the information convex of the annulus. By the isomorphism theorem (Proposition \ref{isomorphism-theorem}), the extreme points of the information convex on different annuli are naturally identified with each other so this definition of anyon types does not depend on the choice of annulus. We let $\cL$ denote the set of anyon types, and for each $a\in \cL$ and for each annulus $X$ we let $\rho_{X}^{(a)}$ denote the corresponding extreme point of $\Sigma(X)$.

From Lemma \ref{annulus-factorization}, we deduce that there is a distinguished anyon type $\bone\in \cL$, called the vacuum sector. This is the element $\rho_{X}^{(\bone)}=\rho_X$ in $\Sigma(X)$ obtained by reducing the reference state onto the annulus $X$. The A0 axiom implies that $\rho$ has the factorization property in Eq.~\eqref{factorization-property}, and so $\rho_{X}^{(\bone)}$ is extreme by the second part of Lemma \ref{annulus-factorization}.

We now prove some basic structural results about anyons in our formalism of topological order. To begin, we prove a factorization property for extreme points on the annulus information convex.

\begin{lem}\label{annulus-factorization} Let $X$ be an annulus. Let $B$ be the boundary region of the annulus and let $C$ be its interior, so $X=BC$ and $B$ is topologically a disjoint union of two annuli. Let $B_0$, $B_1$ be the connected components of $B$. For all extreme points $\rho_{X}^{(a)}$ of $\Sigma(X)$,

\begin{equation}
\label{factorization-property}
\rho_{B}^{(a)}=\rho_{B_0}^{(a)}\otimes \rho_{B_1}^{(a)}.
\end{equation}

Conversely, every state in $\Sigma(X)$ which factorizes as in Eq.~\eqref{factorization-property} is extreme.
\end{lem}
\begin{proof}
Suppose there is some decomposition $\sigma_{B}=\sum_{a,b}p_{ab}\sigma_{B_0}^{(a)}\otimes \sigma_{B_1}^{(b)}$, where $\sigma_{B_0}^{(a)}$, $\sigma_{B_1}^{(b)}$ are extreme points of $\Sigma(B_0)$ and $\Sigma(B_1)$ respectively. Tracing first to $B_0$ and applying the recovery map $R_{B_0\to X}$ gives

\begin{equation}
\sigma_{X}=\sum_{a}\left(\sum_{b}p_{ab}\right)\sigma_{X}^{(a)}.
\end{equation}

Since $\sigma_{X}$ is extreme, $\sum_{b}p_{ab}$ is non-zero for a unique value of $a$. Similarly, by tracing first to $B_1$ and applying the recovery map $R_{B_1\to X}$, the sum $\sum_{a}p_{ab}$ must be non-zero for a unique value of $b$. Thus, $p_{ab}$ is supported at a unique $(a,b)$ pair, so $\sigma_{B}$ factorizes as desired.

To prove the converse statement, suppose that $\sigma_X$ is not extreme. We decompose $\sigma_X$ as a convex combination of extreme points, reduce it to the boundary, and apply the factorization property to each extreme point. This expansion expresses $\sigma_B$ as a linear combination of orthogonal pure tensors, and thus $\sigma_B$ is not itself factorized.
\end{proof}

We now prove the {\em simplex theorem} (Proposition \ref{anyon-types}), which characterizes the structure of the information convex of the annulus:

\begin{prop}\label{anyon-types} Let $X$ be an annular region. The set $\cL$ of extreme points of $\Sigma(X)$ is finite. Moreover, $\Sigma(X)$ is the convex hull of its extreme points,

\begin{equation}
    \Sigma(X)=\left\{\left. \sigma_X\right| \sigma_X =\sum_{a\in \cL}p_a \rho_X^{(a)},\,\, \sum_{a\in \cL}p_a=1,\,\, p_a\ge0 \right\}.
\end{equation}
\end{prop}
\begin{proof}
We argue using fidelities. Let $\sigma_X$, $\sigma_X'$ be extreme points. Factorizability gives

\begin{align}
F(\sigma_{X},\sigma_{X}')&\leq F(\sigma_B,\sigma_B')\\
&= F(\sigma_{B_0},\sigma_{B_0}')F(\sigma_{B_1},\sigma_{B_1}').
\end{align}

Now, $\sigma_{X}=R_{B_0\to X}[\sigma_{B_0}]=R_{B_1\to X}[\sigma_{B_1}]$ and similarly for $\sigma_{X}'$. So, applying recovery maps and using the monotonicity of fidelity under channels yields

\begin{equation}
F(\sigma_{X},\sigma_{X}')\leq F(\sigma_{X},\sigma_{X}')^2.
\end{equation}

Thus, $F(\sigma_{X},\sigma_{X}')$ is either $0$ or $1$ since $0\leq F(\sigma_{X},\sigma_{X}')\leq 1$, which implies the desired structure theorem.
\end{proof}

\subsubsection{A0 parent Hamiltonian}
\label{A0-parent-ham}

As we move towards defining fusion spaces, it is useful to work with a parent Hamiltonian of our genuine topological state. This parent Hamiltonian is defined using the A0 axiom, and its ground spaces encode some intuitive notion of low-energy subspaces of the effective topological quantum field theory. We call this the {\em A0 parent Hamiltonian}.

To define the A0 parent Hamiltonian, we need the following alternate characterization of the A0 axiom, coming from the structure theorem for quantum Markov states \cite{hayden2004structure}. It is from this characterization that the A0 axiom gets the name ``local purifiability''.

\begin{lem}[\cite{kim2026upcoming}]\label{local-purifiability} Let $\rho_{BC}$ be a bipartite quantum state. The state $\rho$ admits a purification $\rho_{ABC}$ with $\rho_{AC}=\rho_A\otimes \rho_C$ there exists an abstract decomposition $B=(B_0\otimes B_1) \oplus B_2$ such that

\begin{equation}
\label{factorization-A0}
\rho_{BC} = \rho_{B_1}\otimes \rho_{B_0C}
\end{equation}

with $\rho_{B_0C}$ pure\footnote{The $B_2$ term  is omitted in Eq.~\eqref{factorization-A0} as a way of stipulating that $\rho_{B_2C}=0$. We refer to $B_2$ as a ``zero term'' in this decomposition, and we shall later find it convenient to ignore $B_2$ in our discussion.}. 
\end{lem}

Now, let $X$ be a (possibly immersed) two-dimensional region with some number of boundary components. We define the A0 parent Hamiltonian on $X$ as follows, following Fig.~\ref{triple-puncture}. We first define the terms which are supported on the bulk of $X$. Let $Y\subset X$ be an $O(1)$-sized topological ball. Writing $Y=BC$ with $B$ an annular region surrounding the interior $C$ of $Y$, we use A0 (as in Lemma \ref{local-purifiability}) to factorize $B=(B_0\otimes B_1)\oplus B_2$ such that $\rho_{B_0 C}$ is pure. We define $h_Y = 1-\rho_{B_0C}$. This definition is chosen so that if $\sigma_{Y}$ is a ground state of $h_Y$, then $\sigma_{B_0C}=\rho_{B_0C}$, so $\sigma_{C}=\rho_{C}$. That is, ground states of $h_Y$ look like the reference state $\rho$ on the interior of $Y$.

\begin{figure}
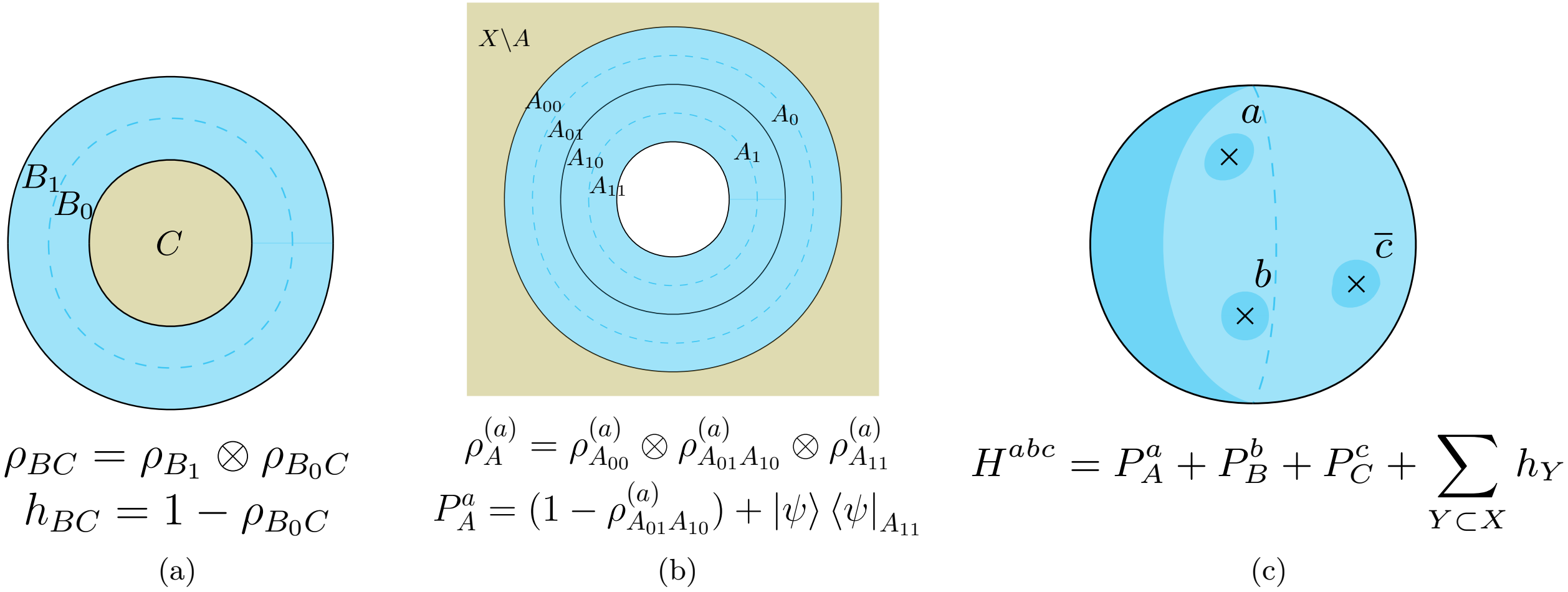

    \centering
    \begin{subfigure}[b]{0.22\linewidth}
        \centering
        \resizebox{\linewidth}{!}{\input{diagrams/A0-parent-ham.tikz}} 
        \subcaption{}
    \end{subfigure}%
    $\,\,\,\,\,\,\,\,\,\,$
    \begin{subfigure}[b]{0.3\linewidth} 
        \centering
        \resizebox{\linewidth}{!}{\input{diagrams/A0-boundary-term.tikz}}
        \subcaption{}
    \end{subfigure}
    $\,$
    \begin{subfigure}[b]{0.37\linewidth} 
        \centering
        \resizebox{\linewidth}{!}{\input{diagrams/sphere-fusion.tikz}}
        \subcaption{}
    \end{subfigure}
    
    \caption{
        (a) The A0 parent Hamiltonian terms $h_{BC}$ for $\rho$ on disks are defined by taking the rank-1 projection $1-\rho_{B_0C}$ associated with local purifications of $\rho_C$ on a subset of degrees of freedom $B_0$ in $B$.
        (b) The A0 parent Hamiltonian terms $P_A^a$ for $\rho$ on boundary components are defined by taking the sum of two sub-terms, one which applies a rank-1 projection $1-\rho^{(a)}_{A_{01}A_{10}}$ onto states which host the sector $a$ on the annulus $A$, and another rank one projection $\ket{\psi}\bra{\psi}_{A_{11}}$ which fixes the extraneous degrees of freedom around the boundary.
        (c) The ground states of the A0 parent Hamiltonian $H^{a,b}_c$ can be thought of as states on the sphere with excitations of types $a$, $b$, and $\overline{c}$.
    }
    \label{triple-puncture}
\end{figure}

The Hamiltonian $\sum_{Y\subset X}h_Y$ defined by taking the $h_Y$ terms for all $O(1)$-sized balls in $X$ is already a nice object to consider. Its ground states all look like the reference state on the interior of all balls. In particular, restricting to the interior $X^{-}$ of the overall region, every ground state induces an element of $\Sigma(X^{-})$. However, the ground states can be misbehaved near the boundary---the geometry may be such that there are degrees of freedom straddling the boundary that are not constrained by any of the Hamiltonian terms. So, to get a Hamiltonian whose full ground space is physically meaningful one must add additional terms on each boundary component.

Our boundary Hamiltonian terms depend on an anyon label, and enforce that the boundary component is charged with that anyon type. Let $A$ be a boundary annulus and let $a$ be an anyon type. We define a Hamiltonian term $P^{(a)}_{A}$ supported on $A$, depending on $a$, as follows. Decompose $A=A_0A_1$ for $A_0$ an inner region (toward the bulk region) and $A_1$ an outer region (toward the boundary). Using the factorization of extreme points, we factorize $A_0 =A_{00} \otimes A_{01}$, $A_1 =A_{10} \otimes A_{11}$ (ignoring zero-summands), such that $\rho^{(a)}_{A_{01} A_{10}}$ is pure. We define $P^{(a)}_{A} = (1 - \rho^{(a)}_{A_{01} A_{10}}) + (1-\ket{\psi}_{A_{11}}\bra{\psi}_{A_{11}})$, where $\ket{\psi}_{A_{11}}$ is an arbitrarily chosen pure state on $A_{11}$. 

The overall A0 parent Hamiltonian on $X$ with boundary labels ${\{\bf a\}} = \{a_A\}_{A\in |\partial X|}$ is thus defined as

\begin{equation}
H_X^{{\{\bf a\}}}=\sum_{A \in |\partial X|}P_{A}^{(a_A)}+\sum_{Y\subset X}h_Y,
\end{equation}
where the sum indexed by $A$ runs over boundary components, and the sum indexed by $Y$ runs over $O(1)$-sized topological balls.

\subsubsection{Fusion rules}
\label{fusion-rules-section}

We now extract the fusion rules from a genuine topological state. The fusion rules are characterized by fusion coefficients, natural numbers $N^{ab}_c$ for any triple of anyon types $a,b,c$, which count the number of linearly independent splitting operators which take a state with a single anyon of type $c$ and output a state with two anyons of type $a$ and $b$.

The way we define these fusion rules is by considering a two-holed annulus $X$, as in Fig.~\ref{information-convex}. Given any three anyon types $a$, $b$, $c$, we consider the convex subset $\Sigma(X)^{abc}\subseteq \Sigma(X)$ consisting of all states whose restriction to the annulus around the leftmost hole is the extreme point corresponding to $a$, whose restriction to the rightmost hole is the extreme point corresponding to $b$, and whose restriction to the outer annulus is the extreme point corresponding to $c$. We refer to these annular regions on which $a$, $b$, $c$ live as $A$, $B$, $C$ respectively.

The fusion coefficients are defined using $\Sigma(X)^{abc}$ as follows. We show in Proposition \ref{Hilbert-space-theorem} that there is an equivalence $\Sigma(X)^{abc}\cong \mathsf D(V^{ab}_c)$ between $\Sigma(X)^{abc}$ and the convex set of density operators on some finite-dimensional Hilbert space $V^{ab}_c$. We define $N^{ab}_c=\dim(V^{ab}_c)$. The space $V^{ab}_c$ is defined as the ground space of the A0 parent Hamiltonian on a two-holed disk with appropriate boundary labels, which can be interpreted physically as the space of the states on the sphere with three anyons $a,b,\overline{c}$ at distinguished sites, as in Fig.~\ref{triple-puncture}(c). More generally, by considering a region with $n$ holes, we define a space $\Sigma(X)^{a_1\ldots a_nc}\subseteq \Sigma(X)$ with the chosen anyon types around its boundary components, and we similarly use Proposition \ref{Hilbert-space-theorem} to define the fusion coefficient $N^{a_1\ldots a_n}_c$.

\begin{prop}\label{Hilbert-space-theorem} For any $n$-holed region $X$, and for any anyon types $a_1\ldots a_n$, $c$, there is an equivalence of convex sets $\Sigma(X)^{a_1\ldots a_nc}\cong \mathsf D(V^{a_1\ldots a_n}_{c})$, where $V^{a_1\ldots a_n}_c$ is the ground space of the A0 parent Hamiltonian $H^{a_1\ldots a_nc}$ on $X$ with labels $a_1\ldots a_n$ on the inner boundary components and $c$ on the outer boundary component.
\end{prop}
\begin{proof} We formulate our proof in the case of a two-holed region $a_1=a$, $a_2=b$ for simplicity, but the argument we give is entirely general. We construct maps back and forth between $\Sigma(X)^{a_1\ldots a_nc}$ and $\mathsf D(V^{a_1\ldots a_n}_{c})$. The forward map is defined via

\begin{align}
\Sigma(X)^{abc} &\to \mathsf D(V_{c}^{ab})\\
\sigma &\mapsto \tr_{A_{11} B_{11}C_{11}}(\sigma)\otimes \ket{\psi}\bra{\psi}_{A_{11}B_{11}C_{11}}\nonumber
\end{align}

where $\ket{\psi}_{A_{11}B_{11}C_{11}}=\ket{\psi}_{A_{11}}\otimes \ket{\psi}_{B_{11}}\otimes \ket{\psi}_{C_{11}}$ is the tensor product of the pure states involved in the definition of the $P_{A}^{(a)}$, $P_B^{(b)}$, $P_C^{(c)}$ terms in the A0 parent Hamiltonian. The backwards map is defined as

\begin{align}
\mathsf D(V_{c}^{ab}) & \to \Sigma(X)^{abc}\\
\sigma &\mapsto R_{X\setminus ABC\to X}[\sigma_{X\setminus ABC}]\nonumber
\end{align}

This second map has the desired codomain since every ground state of $H^{abc}$ looks like $\rho$ on the interior of all balls, and hence $\sigma_{X\setminus ABC}\in \Sigma(X\setminus ABC)$. Thus, since recovery maps send information convex states to information convex states (Proposition \ref{isomorphism-theorem}), the codomain is as desired.

It can be verified from the definitions that these maps compose back-and-forth to the identity, completing the proof.
\end{proof}

\subsubsection{Fusion ring axioms}

We now demonstrate that our fusion rules $\{N^{ab}_c\}$ satisfy the axioms of a fusion ring (as defined e.g. in Ref. \cite{etingof2015tensor}). In particular, this means that we demonstrate that fusion coefficients have a notion of antiparticle and follow an associativity rule. A first result about the fusion rules is the following:

\begin{prop}\label{identity-fusion-rules}For any two anyon types $a,b\in \cL$,
\begin{equation}
    N_a^{\bone b} = \delta_{ab}.
\end{equation}
\end{prop}
\begin{proof} Filling in the hole whose boundary annulus is in the vacuum sector using Proposition \ref{merging-A0} induces an equivalence between $\Sigma(X)^{\bone ba}$ and the information convex of an annulus whose inner annulus is in sector $b$ and whose outer annulus is in sector $a$. However, the inner sector and outer sector of an annulus must be the same so $\Sigma(X)^{\bone ba}$ is empty when $b\neq a$. When $b=a$, $V^{\bone a}_b$ is one dimensional from the simplex theorem (Proposition \ref{anyon-types}). 
\end{proof}

\begin{figure}
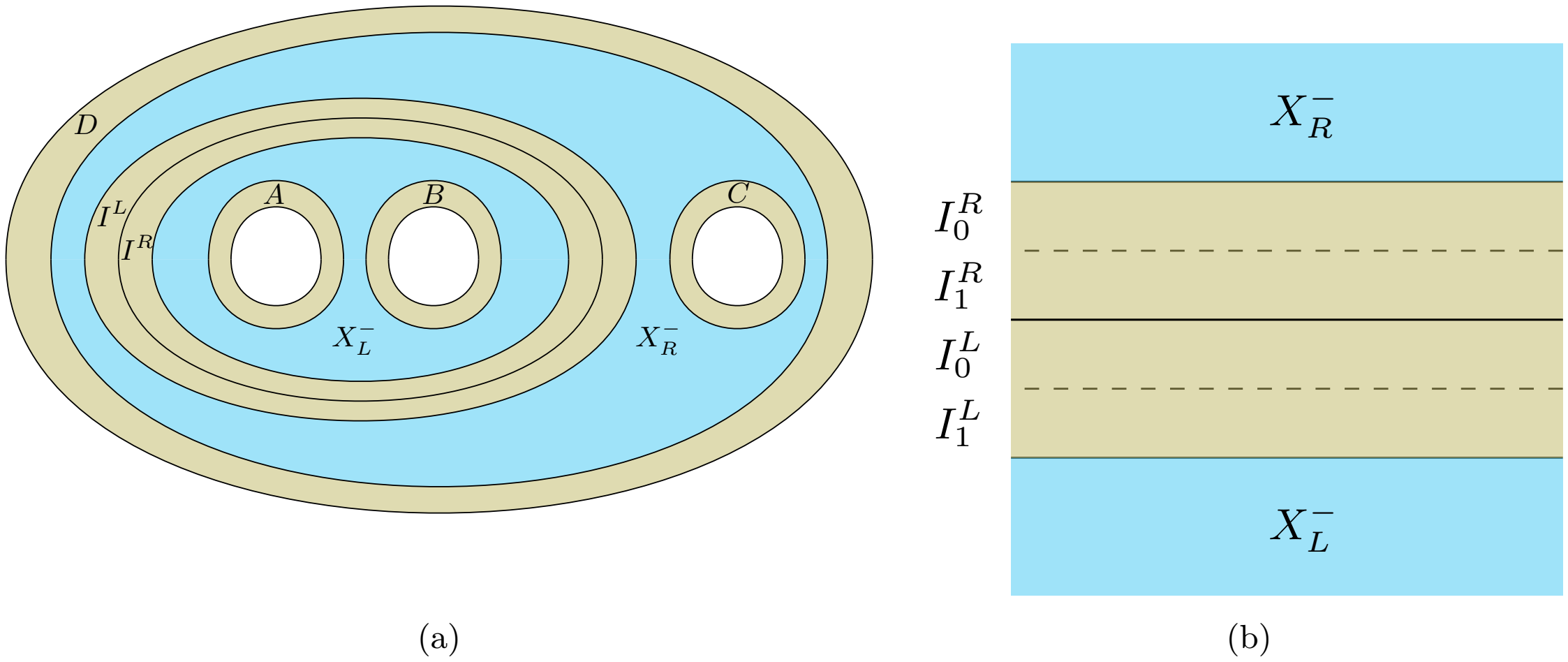

    \centering
    \begin{subfigure}[b]{0.47\linewidth}
        \centering
        \resizebox{\linewidth}{!}{\input{diagrams/glueing-associativity.tikz}} 
        \subcaption{}
    \end{subfigure}%
    \quad
    \begin{subfigure}[b]{0.35\linewidth} 
        \centering
        \resizebox{\linewidth}{!}{\input{diagrams/boundary-decomposition.tikz}}
        \subcaption{}
    \end{subfigure}
    
    \caption{
        (a) The regions involved in the proof of the associativity of fusion coefficients.
        (b) The decomposition of the regions $I^L$ and $I^R$ coming from the definition of the A0 parent Hamiltonian.
    }
    \label{boundary-associativity}
\end{figure}

We now demonstrate an associativity relation.

\begin{prop}\label{associativity-fusion-rules} For all anyon types $a,b,c,d\in \cL$,

\begin{equation}
    N^{abc}_d = \sum_{i \in \cL} N_i^{ab} N_d^{ic} = \sum_{j\in \cL} N_d^{aj} N_j^{bc}.
\end{equation}

\end{prop}

\begin{proof} Consider a disk with three holes, labeled $A$, $B$, $C$ as in Fig.~\ref{boundary-associativity} (a). We shall show that  $N_d^{abc} = \sum_i N_i^{ab} N_d^{ic}$; the relation $N_d^{abc}= \sum_j N_d^{aj} N_j^{bc}$ follows similarly. We argue by constructing an isomorphism

\begin{equation}\label{overall-eq}
V^{abc}_d \xrightarrow{\sim}\bigoplus_{i\in \cL} V^{ab}_i \otimes V^{ic}_d.
\end{equation}

Consider an annular region surrounding the $A$ and $B$ holes. For every anyon type $i\in\cL$, let $(V^{abc}_d)_i$ denote the ground states of the parent Hamiltonian which have charge $i$ along this annulus. There is a projector $P_i: V^{abc}_d\to (V^{abc}_d)_i$, defined by factorization of extreme points as in the definition of the A0 parent Hamiltonian. The natural summation map $\bigoplus_{i\in \cL}(V^{abc}_d)_i\to V^{abc}_d$ is an isomorphism, because the projections are orthogonal and $\ket{\psi}=\sum_{i\in \cL}P_i\ket{\psi}$.

We now work on demonstrating an isomorphism $(V^{abc}_d)_i\cong V^{ab}_i\otimes V^{ic}_d$. Decompose $X=X_L X_R$ where $X_L$ is a two-holed region surrounding the holes $A$, $B$, and $X_R$ is the complementary region with a hole containing both $A$ and $B$, and a hole containing just $C$. Denote by $I^L$, $I^R$ the collars around the boundary of $X_L$ and $X_R$ living in $X_L$ and $X_R$ respectively. This geometry is depicted in  Fig.~\ref{boundary-associativity}. Following the definition of the A0 parent Hamiltonian, we can choose factorizations $I^L = I_{0}^L\otimes I_{1}^L$, $I^R=I_0^R\otimes I_1^R$, such that $\rho_{I^L_0I^R_1}$ is pure and for all $\ket{\psi}_{L}\in V^{ab}_i$ and $\ket{\psi}_R\in V^{ic}_d$, 

\begin{equation}
\ket{\psi}_{X_L}=\ket{\psi}_{X_L\setminus I^L_{0}}\otimes \ket{\psi}_{I^L_{0}},\quad
\ket{\psi}_{X_R}=\ket{\psi}_{X_R\setminus I_{1}^R}\otimes \ket{\psi}_{I^R_{1}}.
\end{equation}

The map $V^{ab}_i\otimes V^{ic}_d\to (V^{abc}_d)_i $ is defined by associating to $\ket{\psi}_{X_L}$ and $\ket{\psi}_{X_R}$ the vector

\begin{equation}\label{glue-two}
\ket{\psi}_{X_L\setminus I^L_{0}}\otimes \ket{\rho}_{I^L_{0}I^R_{1}}\otimes \ket{\psi}_{X_R\setminus I^R_{1}}\in (V^{abc}_d)_i,
\end{equation}

where $\ket{\rho}_{I^L_{0}I^R_{1}}$ is any vector with $\rho_{I^L_{0}I^R_{1}}=\ket{\rho}_{I^L_{0}I^R_{1}}\bra{\rho}_{I^L_{0}I^R_{1}}$. This map is clearly injective, and it is surjective because vectors of the form in Eq.~\eqref{glue-two} span $(V^{abc}_d)_i$. As such we conclude the existence of the isomorphism from Eq.~\eqref{overall-eq}, and counting dimensions concludes the proof.
\end{proof}

\begin{figure}
\resizebox{0.8\linewidth}{!}{\input{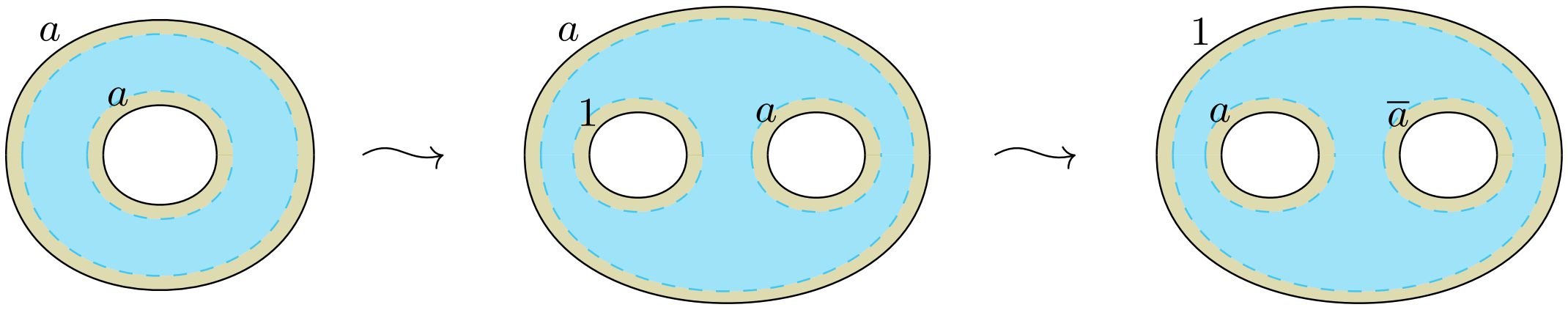}}
\caption{The process for defining antiparticle sectors. We start with an annulus in sector $a$, puncture it, and then apply recovery maps on the sphere to put the vacuum sector onto the outer boundary component. These manipulations are valid by the reverse extensibility result proved in Ref.~\cite{kim2026upcoming}.}
\label{antiparticle-def}
\end{figure}

We now define a notion of antiparticle. Let $a\in \cL$ be an anyon type. We consider an annulus in sector $a$. We then puncture a hole in the annulus. We then consider this two-holed region, embedded on the sphere. By applying recovery maps to deform the region around the sphere, we turn the inner boundary with label $\bone $ into the outer boundary. The outer boundary with label $a$ becomes an inner boundary. We define the label of the inner boundary to be $\overline{a}$. This process is depicted in Fig.~\ref{antiparticle-def}.

\begin{prop}\label{antiparticle-unique} For all $a,b,c\in {\cL}$, we have that

\begin{equation} 
N_\bone^{ab} = \delta_{b\overline{a}},
\end{equation}

and $N^{ab}_c = N^{b \overline{c}}_{\overline{a}}$
\end{prop}

\begin{proof}

Consider the two-holed region with inner labels $a$, $b$ and with outer label $c$. We argue using the same manipulations as in Fig.~\ref{antiparticle-def}. These manipulations are valid by the reverse extensibility result proved in Ref.~\cite{kim2026upcoming}. That is, we immerse onto the sphere and recover so that $a$ moves to the outer label, we get to a state whose outer label is $\overline{a}$ (by the definition of $\overline{a}$) and whose inner labels are $b$ and $\overline{c}$. This manipulation induces an isomorphism of information convex sets by Proposition \ref{isomorphism-theorem}, and so by comparing dimensions we conclude that $N^{ab}_c = N^{b\overline{c}}_{\overline{a}}$. Applying this relation with $c=\bone$ gives the first statement of the proposition, and applying it twice in a row gives the second statement. 
\end{proof}

\subsection{Anyon diagramatic language}
\label{anyon-diagramatic-language}

We now move on to constructing a coherent theory of string and fusion operators, with a corresponding diagramatic language. Two points to keep in mind during this process: naively UMTCs give a (1+1)D diagramatic language, so one needs to project the (2+1)D spacetime picture onto a (1+1)D slice to get a coherent picture. Secondly: if we are not careful with our phase conventions the string diagrams won't satisfy the desired coherence relations. To resolve this issue, we need to be careful about where our fusion takes place.

\subsubsection{States with anyons}

We now introduce some formalism for consistently discussing states with anyons at specific sites. Let $a$ be an anyon type and let $Y=BC$  be an $O(1)$-sized disk with $C$ the interior of $Y$ and $B$ an annulus surrounding $C$. Choose factorizations $B =B_0\otimes B_1$, as well as $B_{0}=B_{00}\otimes B_{01}$ and $B_{1}=B_{10}\otimes B_{11}$ (ignoring zero terms), such that $\rho_{B_{01}B_{10}}^{(a)}$ is pure. We say that a state $\sigma_{BC}$ has a {\em purified anyon of type $a$} (or more simply an anyon of type $a$) at $Y$ if $\sigma_{B}=\rho_{B}^{(a)}$ is the extreme point of $\Sigma(B)$ corresponding to $a$, and $\sigma_{B_{11}C}$ is pure. Note in particular that this means anyons cannot live arbitrarily close to one another. Anyons are not localized to points, but instead to balls which are not allowed to intersect.

Purified anyons can also be described in terms of A0 parent Hamiltonians. Associated to the topological disk region $Y$ and the anyon type $a$, one defines a Hamiltonian term by

\begin{equation}
\label{purified-anyon-term}
P^a = (1-\rho_{B_{01}B_{10}}^{(a)})+ (1- \ket{\psi}\bra{\psi}_{B_{11}C})
\end{equation}

where $\ket{\psi}_{B_{11}C}$ is an arbitrarily chosen pure state on $B_{11}C$. The Hamiltonian term in Eq.~\eqref{purified-anyon-term} forces the existence of a purified anyon living in the interior of $Y$. These terms are compatible with the other A0 parent Hamiltonian terms in the sense that when put together they make a frustration-free Hamiltonian which can energetically enforce any configuration of anyons. 

\subsubsection{String operators}

\begin{figure}
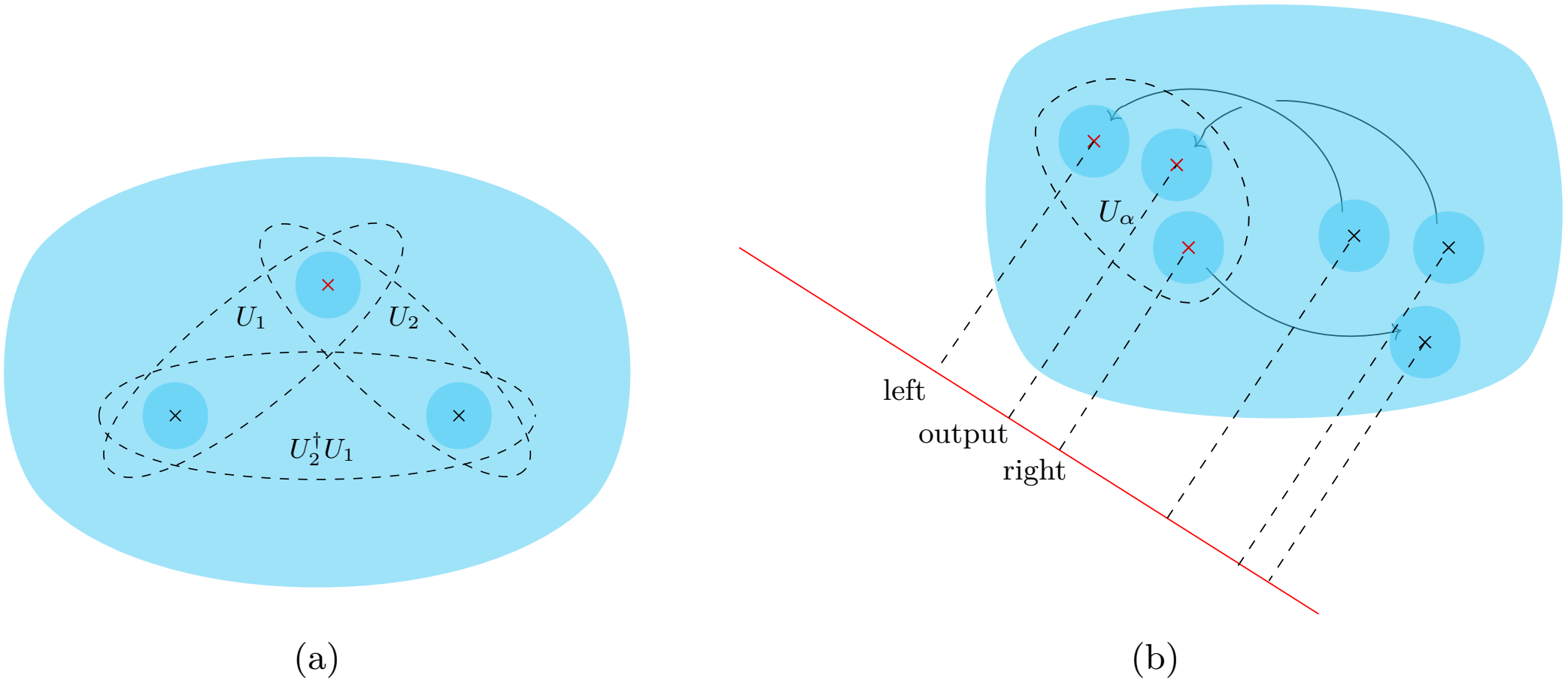

    \centering
    \begin{subfigure}[b]{0.33\linewidth}
        \centering
        \resizebox{\linewidth}{!}{\input{diagrams/string-operators.tikz}} 
        \subcaption{}
    \end{subfigure}%
    \quad\quad
    \begin{subfigure}[b]{0.42\linewidth} 
        \centering
        \resizebox{\linewidth}{!}{\input{diagrams/fusion-line.tikz}}
        \subcaption{}
    \end{subfigure}
    
    \caption{
        (a) The string operator between two sites is defined by first moving from the initial site to the distinguished site, and then going from the distinguished site to the final site. By Uhlmann's theorem, this process is equivalent to acting by a unitary which can be localized to any simply connected region surrounding the initial and final sites.
        (b) Fusion and splitting operators are defined by first applying string operators to move to some distinguished sites, then applying a fusion operator at those distinguished sites, and then returning back.
    }
    \label{string-operators}
\end{figure}

We now discuss how to define a coherent language of string operators. To begin we choose a distinguished site, which serves as a reference for our calculations. At first we only define string operators which move anyons to this distinguished site.

We define the string operators by the following procedure. Consider a state which has a single anyon at the site we are moving from. Choose a large disk containing both the site we are moving from and the distinguished site. Using local purifiability, we purify the boundary of this disk so that the overall state is pure. Separately, consider such a purification for the state with a single anyon living at the distinguished site. Now, both of these states are pure states whose reduced density matrices look identical outside of any simply connected region containing both of the points. Thus, by Uhlmann's theorem, for any simply connected region containing both of the points there is a unitary localized to that region which sends one of the states to the other. This operator is our string operator which moves an anyon at one site to an anyon at the other.

We now define string operators between any two sites as follows. As before, choose a large disk surrounding both the site we are moving from, the site we are moving to, and the distinguished site. Consider the pure state with a single anyon at the site we are moving from, as well as the pure state with a single anyon at the site we are moving to. Let $U_1$ be the unitary transporting the first anyon to the distinguished site and let $U_2$ be the unitary transporting the second anyon to the distinguished site. Consider the operator $U_2^\dagger U_1$. By construction, this operator sends the state with a single anyon at the first site to the state with a single anyon at the second site, up to some phase. Since the two states have the same reduced density matrix outside of any simply connected region containing the two active sites, Uhlmann's theorem says that there is an operator localized to any simply connected region containing the two active sites which has the same action \cite{uhlmann1976transition}. We define this to be the string operator between the two sites.

We now verify that these string operators compose appropriately. Let us choose three sites, labeled $x_1$, $x_2$ and $x_3$. Consider the operators $U_{12}$ and $U_{23}$ which move an $a$-type anyon from $x_1$ to $x_2$ and from $x_2$ to $x_3$, respectively. If the union of the regions on which $U_{12}$ and $U_{23}$ act is simply connected, then there is a string operator $U_{13}$ which moves an anyon from $x_1$ to $x_3$ along this region. We argue now that

\begin{equation}
    U_{13}=U_{23}U_{12}.
\end{equation}

To see this, we choose three globally purified states with single anyons at $x_1$, $x_2$, and $x_3$. On these purifications, $U_{12}$ acts as $U_{2}^\dagger U_1$, $U_{23}$ acts as $U_{3}^\dagger U_{2}$, and $U_{13}$ acts as $U_{3}^\dagger U_1$, by construction. Thus,

\begin{equation}
    U_{23}U_{12}=(U_3^\dagger U_2)(U_2^\dagger U_1)=U_3^\dagger U_1=U_{13}
\end{equation}

as desired.

\subsubsection{Choosing a line, and fusion/splitting operators}

We now discuss how to define splitting and fusion operators. To resolve ambiguities, it is useful to choose a distinguished geometric line, to use as a 1D reference for our 2D fusion/splitting operators. This line is chosen in the plane, but sufficiently far so that it does not overlap the geometry on which $\rho$ is defined.

We additionally choose three distinguished sites. These sites are referred to as the left fusion site, the right fusion site, and the fusion output site. After projecting onto the line, these sites should be arranged so that the left fusion site, fusion output site, and right fusion site are in order, as depicted in Fig.~\ref{string-operators} (b).

It is simpler to define splitting operators than fusion operators. These splitting operators are labeled by elements $\alpha \in V_{c}^{ab}$ of the fusion space. Given any disk, we consider both the state with a single $c$-type anyon on the disk as well as the state with a pair of $a$ and $b$ anyons whose fusion channel is labeled by $\alpha$. These states are identical on the complement of the disk, and therefore differ by a unitary operator $U_{\alpha}$ on the disk. We can act on any state which has a $c$-type anyon at the distinguished site to create a state with a pair of $a$ and $b$ anyons.

The fusion operator associated to $\alpha$ is non-unitary, and is defined as follows. First, one applies a projection onto the space of states whose reduced density matrix on the two-holed region is $\ket{\alpha}\bra{\alpha}$, which is possible since $\ket{\alpha}\bra{\alpha}$ is extreme so we can use the factorization of extreme points. Then, one applies $U_{\alpha}^{-1}$, which has the desired action by construction.

We now define more general splitting operators. Consider any three sites, arranged from left to right. We define a splitting operator which takes a state with anyon $c$ at the middle site and creates a state with anyons $a$ and $b$ at the left and right sites, such that the reduced density matrix on the two-holed region is $\ket{\alpha}\bra{\alpha}$. Importantly here we identified the information convex of the two-holed region at the sites we are splitting at with the information convex at the distinguished sites. This is possible because we can choose a series of recovery maps and partial trace operations which move the active sites to the distinguished sites unambiguously by stipulating that, relative to the line, the left anyon stays to the left of the right anyon.

To define the splitting operator, we act as follows. First, we apply a string operator to move the active site to the distinguished output site. Then, we apply the splitting operator $U_{\alpha}$ there. Then, we apply string operators to move the two obtained anyons back to the desired positions, while maintaining their orientation relative to the line.

The fact that moving an anyon and then splitting it is the same as splitting and then moving follows directly from the consistency of the string operators. Namely, every splitting operator is defined by first moving to the distinguished sites and splitting there, so any two splitting operators differ by precomposing and postcomposing by string operators, and so long as the string operators have the same start and end points they must act the same on purified states by construction.

\subsection{$F$-symbols and $R$-symbols}

\begin{figure}
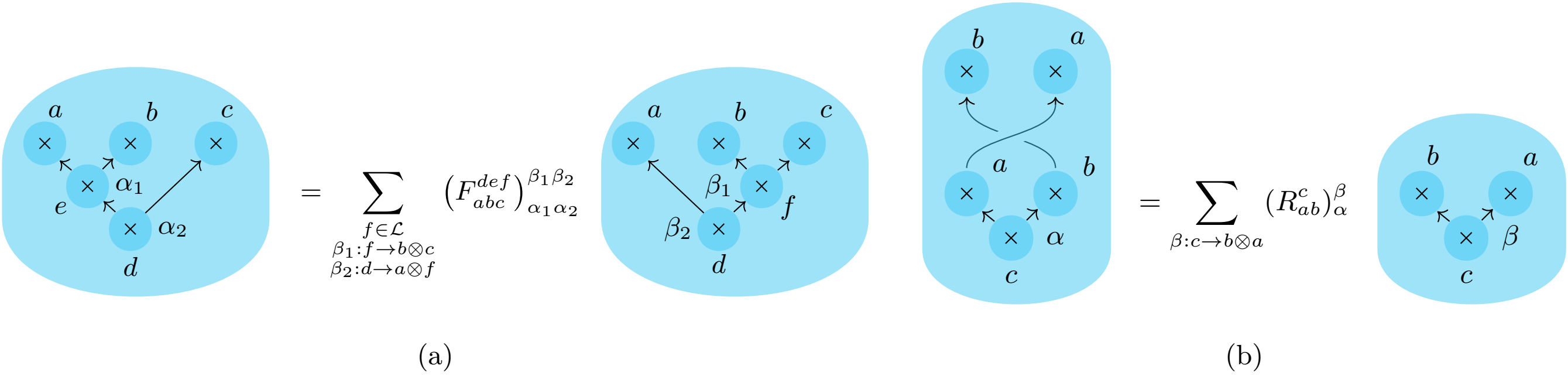

    \centering
    \begin{subfigure}[b]{0.56\linewidth}
        \centering
        \resizebox{\linewidth}{!}{\input{diagrams/F-symbol.tikz}} 
        \subcaption{}
    \end{subfigure}%
    \hfill%
    \begin{subfigure}[b]{0.42\linewidth} 
        \centering
        \resizebox{\linewidth}{!}{\input{diagrams/R-symbol.tikz}}
        \subcaption{}
    \end{subfigure}
    
    \caption{
        (a) $F$-symbols capture the associative structure of anyon fusion. 
        (b) $R$-symbols capture the structure of anyon braiding.
    }
    \label{F-and-R-symbols}
\end{figure}

We now define $F$-symbols and $R$-symbols. To be more consistent with categorical language, we refer to elements $\alpha \in V_{c}^{ab}$ as morphisms from $c$ to $a\otimes b$, and use the notation $\alpha: c\to a\otimes b$. To define the $F$-symbols and $R$-symbols, we choose a distinguished basis of $V_{c}^{ab}$ for all $a,b,c$. The construction of $F$-symbols is demonstrated in Fig.~\ref{F-and-R-symbols}(a). Each $F$-symbol has 10 indices,

\begin{equation}
    \left(F_{d;e,f}^{a,b,c}\right)^{\alpha_1 \alpha_2}_{\beta_1 \beta_2},\,\, a,b,c,d,e,f\in \cL, \,\,\substack{\alpha_2: d\to e\otimes c\\ \alpha_1: e\to a\otimes b},\,\, \substack{\beta_1: d\to a\otimes f\\ \beta_2: f\to b\otimes c}
\end{equation}

The $F$-symbol is defined as follows. Given $\alpha_1$, $\alpha_2$, there is a fusion process which takes a single $d$ anyon and first uses $\alpha_2$ to split it into an $e$ anyon and a $c$ anyon, and then uses $\alpha_1$ to split the $e$ anyon into an $a$ anyon and a $b$ anyon. After tracing out regions surrounding the anyons and changing the boundary regions, we identify the state obtained by the splitting process with an element of $V^{abc}_d$. Varying over all $\alpha_1$, $\alpha_2$, this gives an orthonormal basis of $V^{abc}_d$ by counting dimensions with Proposition \ref{associativity-fusion-rules}. Similarly, splitting $d$ to $a$, $f$ and then splitting $f$ to $b,c$ we get another orthonormal basis of $V^{abc}_d$. The $F$-matrix $F^{abc}$ is the unitary change of basis matrix between the $(\alpha_1,\alpha_2)$ basis and the $(\beta_1,\beta_2)$ basis for $V^{abc}_d$.

The construction of $R$-symbols is depicted in Fig.~\ref{F-and-R-symbols}(b). Each $R$-symbol has 5 indices,

\begin{equation}
    (R_{c}^{ab})^{\alpha}_{\beta},\,\, a,b,c\in \cL,\, \alpha: c\to a\otimes b,\,\, \beta:c\to b\otimes a.
\end{equation}

The $R$-symbols are defined as the matrix coefficients in the distinguished basis of the linear map $R:V^{ab}_c\to V^{ba}_c$ induced by using string operators to braid $a$ around $b$ counterclockwise.

The $F$-symbols and $R$-symbols are not individually invariants of the topological state. In particular, they depend on the choices made in the extraction procedure and the basis of $V^{ab}_c$ chosen. These transformations cause the $F$-symbols and $R$-symbols to differ by a {\em gauge transformation}. By definition, a gauge transformation is an update of the $F$-symbols and $R$-symbols induced by an abstract change of basis on the spaces $V^{ab}_c$. This gauge freedom is the only ambiguity in the extraction procedure:

\begin{prop} The $F$-symbols and $R$-symbols of a genuine topological state are independent of all choices made in their definition, up to gauge transformations.
\end{prop}
\begin{proof} There are several consequential choices involved in the construction of the $F$ and $R$ symbols: the choice of boundary Hamiltonian terms in the definition of $H^{abc}$ used to define $V^{ab}_c$, the choice of distinguished basis of $V^{ab}_c$, and the choices of purification involved in the definition of fusion and splitting operators. The different choices of $H^{abc}$ and local purification can be reconciled by changing the basis of $V^{ab}_c$ by sector-dependent phase factors. So, the only ambiguity in the definition of the $F$-symbols and $R$-symbols is a change of basis, which is a gauge transformation by definition.
\end{proof}

\begin{cor} Let $\rho$ be a genuine topological state. There exists a unitary braided fusion category $\cC$, unique up to equivalence, such that the skeletal data of $\cC$ agrees with the fusion rules, $F$-symbols, and $R$-symbols extracted from $\rho$.
\end{cor}
\begin{proof}
The axioms on the fusion rules, $F$-symbols, and $R$-symbols put us into the situation to apply the reconstruction theorem for skeletal data, which posits the existence of a categorification $\cC$, unique up to equivalence (Ref. \cite{davidovich2013arithmetic} Proposition 3.7 and Ref. \cite{yamagami2002polygonal}). It remains to verify that our skeletal data satisfies the requisite axioms. The fusion rules satisfy the axioms of a fusion ring, as demonstrated in Section \ref{fusion-rules-section}. Our extraction procedure for the $F$-symbols and $R$-symbols are shown to satisfy the pentagon and hexagon because the extraction procedure is isotopy invariant. Going two ways around the commutative diagram which defines the pentagon equation corresponds to producing four anyons using two constructions with isotopic string diagrams, which gives the same answer because of the coherence of our construction of string-diagrams. This method of forcing the pentagon equation is similar to the technique used to prove the main theorem in Ref. \cite{kawagoe2020microscopic}. This gives us enough to extract a braided tensor category. To prove that this tensor category is a fusion category, it remains to demonstrate rigidity, that is, that objects have categorical duals. To prove the existence of duals, we appeal to the main result of Ref. \cite{etingof2024rigidity} which asserts in particular that every semisimple braided tensor category with the fusion property $N^{ab}_{\bone}=\delta_{a\overline{b}}$ has categorical duals.
\end{proof}

\subsection{Coherence theorem for diagramatics}

In this subsection, we discuss in what sense we are able to reason about string operators and splitting operators within the UMTC categorical framework.

The first step is to give a general recipe for turning a physical process into categorical diagrams. Suppose $U$ is a unitary operator acting on some state with a given collection of anyons, such that $U$ is composed of string operators and splitting/fusion operators. We turn $U$ into a (1+1)D decorated spacetime diagram by tracking the string operators, and labeling fusion/splitting using the appropriate morphisms. We then turn this diagram into a categorical morphism by identifying overcrossings/undercrossings with the braiding maps in the category, and by composing all of the maps from bottom to top. This assigns to $U$ a morphism $f_U$ in the category, whose domain and codomain depend on the anyons present at the beginning and at the end of the process. The main coherence theorem is stated as follows:

\begin{thrm}\label{coherent-diagrams} Let $U_1$, $U_2$ be operators made from composing string, splitting, and fusion operators, acting on the space of states with anyons at some fixed locations, such that the outputs of $U_1$ and $U_2$ have anyons at the same locations. If there is an equality of the corresponding categorical morphisms $f_{U_1}=f_{U_2}$, then $U_1$ and $U_2$ act the same on their input states.
\end{thrm}

\begin{proof}
As a first step, we argue that if $U_1$ and $U_2$ project onto the same (1+1)D spacetime diagram then they act the same on their input states. To see this, note that if $U_1$ and $U_2$ have the same spacetime projection then they must differ by how their string operators sit within the projected axis. So, $U_1$ and $U_2$ differ by deforming string operators. However, since we choose our string operators and splitting/fusion operators to be invariant under such deformations, $U_1$ and $U_2$ must act the same.

We now move towards the main statement of Theorem \ref{coherent-diagrams}. Our strategy is to use the equality of morphisms $f_{U_1}=f_{U_2}$ to relate processes $U_1$ and $U_2$ by a finite series of moves. Namely, we show that it is possible to go from the (1+1)D spacetime diagram of $U_1$ to the spacetime diagram of $U_2$ by a finite series of the following moves: breaking a braid into a sum of fusion/splitting using $R$-symbols, using $F$-symbol associativity to change the order of fusion, adding resolutions of the identity, and popping bubbles. These moves are illustrated in Fig.~\ref{reducing-to-standard}(a).

By the definition of $F$-symbols and $R$-symbols, the operator associated to a given spacetime diagram is invariant under all of the moves. Thus, if we show that the spacetime diagrams of $U_1$ and $U_2$ are related by these moves then they must act the same on their input states.

To prove that we can relate the spacetime diagrams of $U_1$ and $U_2$ by the finite series of moves, we first show that every diagram is reducible to a linear combination of diagrams in a standard form which go by applying all fusion operators and then applying all splitting operators, as depicted in Eq.~\eqref{standard-fusion}.

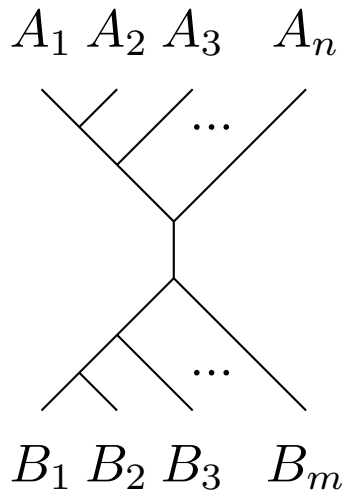
\begin{equation}\label{standard-fusion}
    \input{diagrams/standard-fusion.tikz}
\end{equation}

We now demonstrate how to reduce every spacetime diagram to standard form. By resolving the braiding maps with $R$-symbols we can assume that all of the maps are fusion/splitting operators. Then, by repeatedly adding resolutions of the identity, we can assume that the diagram works by first fusing all the way down to one object, then using just splitting operators, and then using some other fusion/splitting operators. It is a combinatorial fact that any two sequences of splitting operators can be deformed to each other with one-site $F$-symbol associativity moves. Now, we imagine composing our sequence of splitting operators with one of the operators above it. If it is a splitting operator, we add it to our collection of splitting operators. If it is a fusion operator, we first use associativity moves to make the final splitting happen at the same site as the fusion. This forms a bubble, which we then pop. Repeating this process, we are left with a diagram made of first only fusion and then only splitting, as in Fig.~\ref{reducing-to-standard}(b).

Now, since the categorical morphisms were the same the coefficients after reducing to the form in Eq.~\eqref{standard-fusion} must be the same, and thus they correspond to the same physical process, as desired.

\begin{figure}
    \centering
    
    \begin{subfigure}{\linewidth} 
        \centering
        \resizebox{0.8\linewidth}{!}{\input{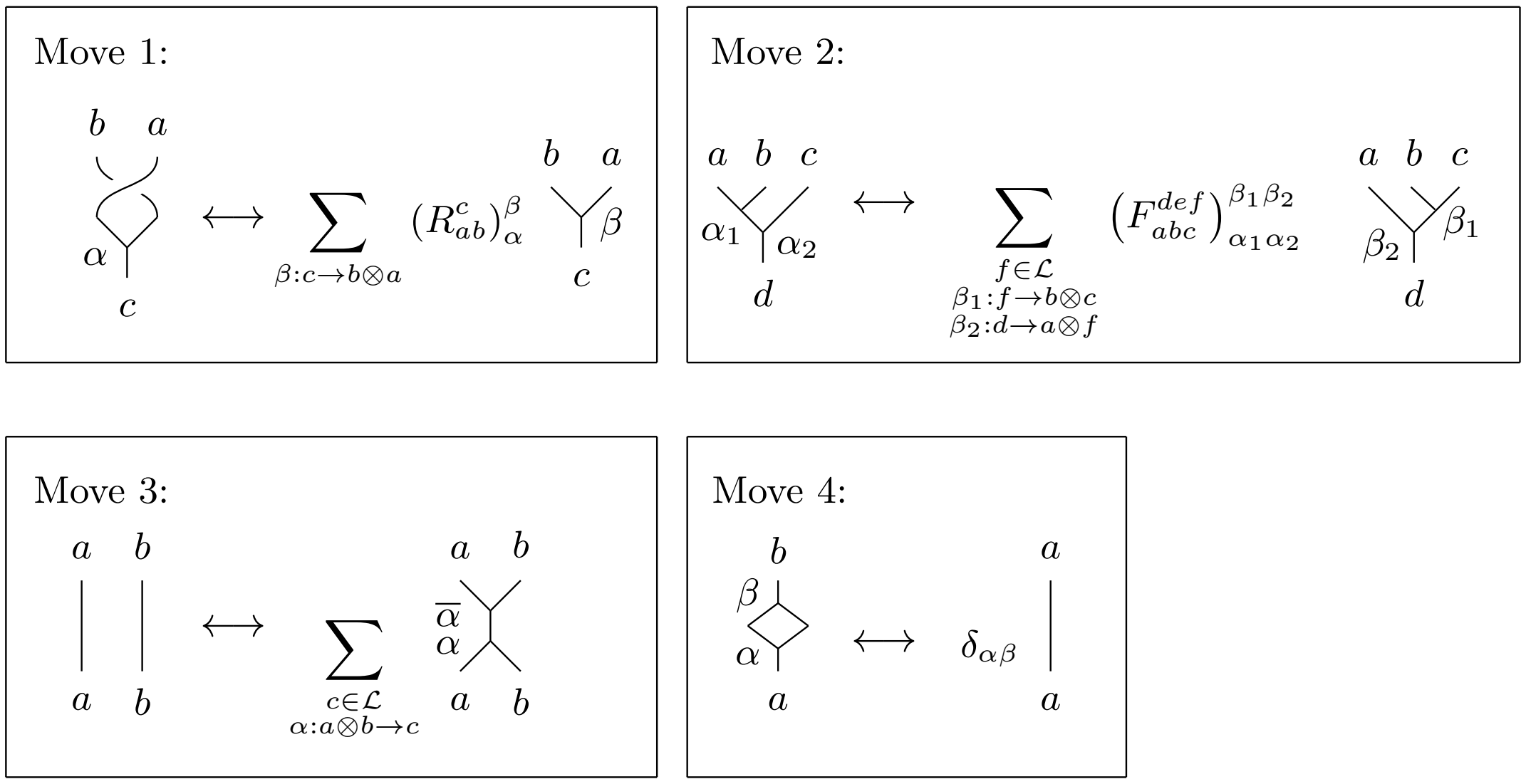}} 
        \subcaption{} 
    \end{subfigure}
    
    \vspace{1em} 
    
    \begin{subfigure}{\linewidth} 
        \centering
        \resizebox{0.7\linewidth}{!}{\input{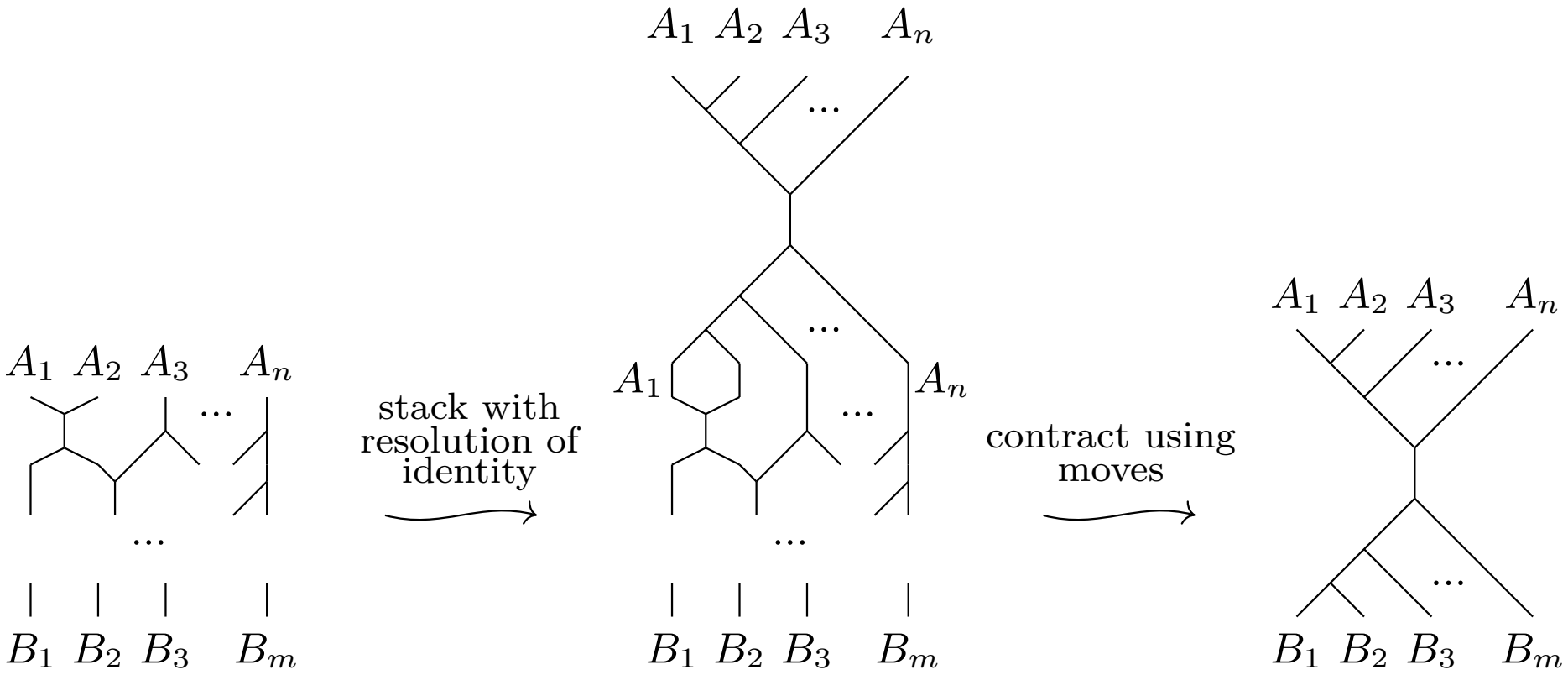}}
        \subcaption{} 

    \end{subfigure}
    
    \caption{
        (a) The list of moves used to reduce spacetime diagrams in the proof of Theorem \ref{coherent-diagrams}. (b) To show that any two fusion diagrams with the same associated morphism induce the same operation, we reduce to a standard form where first only fusion operators are applied and then only splitting operators are applied. This operation works by first inserting a resolution of the identity, and then contracting using $F$-moves and bubble-popping.
    }
    \label{reducing-to-standard}
\end{figure}
\end{proof}

\subsection{Merging probabilities}

The quantum dimensions can be used to describe the unbiased fusion of anyons. We set this up as follows. Consider two annuli in sectors $a$, $b$. Define the state $\rho^{ab}_{\text{merge}}$ to be the state obtained from merging the two annuli using the merging channel from Proposition \ref{merging-A1'}.

The state $\rho^{ab}_{\text{merge}}$ is relevant in the analysis of unbiased fusion in the following sense. Consider two quantum channels $\mathcal{E}_0$, $\mathcal{E}_1$ acting on disjoint regions in the plane, such that $\mathcal{E}_0$ creates an $a$-type anyon near its boundary, and $\mathcal{E}_1$ creates a $b$-type anyon near its boundary. We consider the state obtained by applying both $\mathcal{E}_0$, $\mathcal{E}_1$, and then reducing onto a two-holed region, with one hole surrounding the $a$-type anyon in the domain of $\mathcal{E}_0$ and with the other hole surrounding the $b$-type anyon in the domain of $\mathcal{E}_1$. We claim that this state is always $\rho^{ab}_{\text{merge}}$. Indeed, we imagine breaking up the process into three steps---applying $\mathcal{E}_0 \otimes \mathcal{E}_1$ on disjoint patches, applying merging-A1' to merge the patches, and then tracing everything away from the two-holed region. Since the partial trace and the application of the merging map commute, we can first trace everything away from the two annuli and then merge. The state on the two annuli after tracing is $\rho^{(a)}\otimes \rho^{(b)}$, and so the merged state is $\rho^{ab}_{\text{merge}}$, as desired.

We now compute the structure of $\rho^{ab}_{\text{merge}}$:

\begin{prop}\label{fusion-prob}  For all $a,b \in \cL$,

\begin{equation}
\rho^{ab}_{\mathrm{merge}}=\sum_{c\in \cL}\frac{N^{ab}_c d_c}{d_a d_b}\rho_{V^{ab}_c}^{\mathrm{max}}
\end{equation}

where $\rho_{V^{ab}_c}^{\mathrm{max}}$ denotes the maximally mixed state in $\mathsf D(V^{ab}_c)\cong\Sigma(X)^{abc}$. 
\end{prop}
\begin{proof}
By the discussion above, we can compute $\rho^{ab}_{\text{merge}}$ by considering any pair of channels $\mathcal{E}_0$, $\mathcal{E}_1$ which create $a$ and $b$ separately from the vacuum, and then tracing onto just the region surrounding $a,b$. We do this using the channel $\mathcal{E}_0$ which creates a pair of $(\overline{a},a)$ anyons, and the channel $\mathcal{E}_1$ which creates a pair of $(\overline{b},b)$ anyons. Computing the reduced density matrix on just the region surrounding $a,b$ using fusion category diagramatics (which is valid by Theorem \ref{coherent-diagrams}),

\begin{equation}
\label{naive-merge}
\rho^{ab}_{\mathrm{merge}}=\sum_{\substack{c\in \cL \\ \alpha: c\to a\otimes b}}\frac{\norm{\input{diagrams/two-pairs-merged.tikz}}}{\norm{\input{diagrams/two-pairs.tikz}}} \ket{\input{diagrams/triangle-mult-alpha.tikz}} \bra{ \input{diagrams/triangle-mult-alpha.tikz}}
\end{equation}

The norm of the fusion processes in the denominator of Eq.~\eqref{naive-merge} is

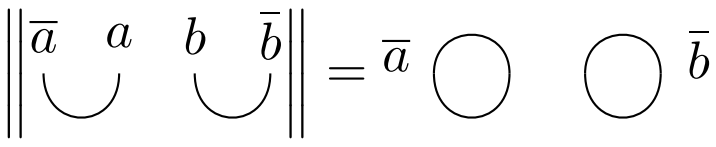
\begin{equation}
\norm{\input{diagrams/two-pairs.tikz}} = \input{diagrams/two-loops.tikz}=d_{a}d_b,
\end{equation}

and similarly for the numerator

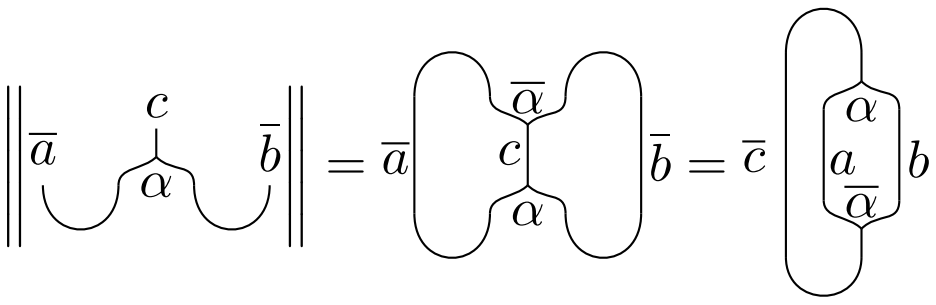
\begin{equation}
\norm{\input{diagrams/two-pairs-merged.tikz}} = \input{diagrams/two-loops-merged.tikz} = \input{diagrams/two-loops-merged-twisted.tikz} = d_c.
\end{equation}

So,

\begin{align*}
\rho^{ab}_{\mathrm{merge}}&=\sum_{\substack{c\in \cL \\ \alpha: c\to a\otimes b}} \frac{d_c}{d_a d_b}\ket{\input{diagrams/triangle-mult-alpha.tikz}} \bra{ \input{diagrams/triangle-mult-alpha.tikz}}\\
&=\sum_{c\in \cL} \frac{d_c N^{ab}_c}{d_a d_b}\left(\frac{1}{N^{ab}_c}\sum_{\alpha: c\to a\otimes b}\ket{\input{diagrams/triangle-mult-alpha.tikz}} \bra{ \input{diagrams/triangle-mult-alpha.tikz}}\right)\\
&=\sum_{c\in \cL} \frac{d_c N^{ab}_c}{d_a d_b}\rho_{V^{ab}_c}^{\text{max}},
\end{align*}

as desired.
\end{proof}

\subsection{Modularity}

In order to extract the full UMTC from a genuine topological state, it remains to prove that the anyon theory extracted so far is modular. The original formulation of the modularity condition is in terms of the {\em $S$-matrix} of the anyon theory, whose coefficients are given by

\begin{equation}
    S_{ab}= \frac{1}{\cD}\input{diagrams/S-matrix.tikz}, 
\end{equation}

where the diagram is evaluated as an abstract categorical morphism. An anyon theory is called {\em modular} if its $S$-matrix is non-degenerate \cite{moore1990lectures}. An alternative formulation of the modularity condition is in terms of transparent objects. A simple object $a$ is called {\em transparent} if for all other objects $b$, the map which braids $a$ all the way around $b$ is equal to the identity on $a\otimes b$. Equivalently, a simple object $a$ is transparent if and only if $S_{ab}=d_a S_{\bone b}$ for all $b$. It is a theorem of Bruguieres that an anyon theory is modular if and only if the only transparent object is $\bone$ \cite{bruguieres2000categories}.

It was shown in Ref. \cite{shi2020verlinde} that the $S$-matrix associated to a state satisfying the usual entanglement bootstrap axioms is non-degenerate. We adapt their proof to our setting, using the modified A1' axiom instead of the original A1 axiom. We also shorten the proof by using Bruguieres' modularity condition instead of the $S$-matrix condition, which is possible due to the fact that we already extracted the rest of the categorical data required to apply Bruguieres' theorem.

\begin{lem}\label{disk-to-annulus} Let $X$ be an annulus. Consider a sub-region $X'$ of $X$ obtained by removing a slice, so that $X'$ has the topology of a disk. Let $\sigma_X$ be the state on $X$ defined by starting with $\rho_{X'}$ and applying the merging map of Proposition \ref{merging-A1'} to construct a state on $X$. Then, $\sigma_X = \sum_{a\in \cL}\frac{d_a^2}{\cD^2}\rho_{X}^{(a)}$.
\end{lem}
\begin{proof}
This follows from applying Proposition \ref{splitting-regions} with $c=\bone$.
\end{proof}

\begin{thrm}\label{final-modularity-theorem} Let $\rho$ be a genuine topological state. The anyon theory associated to $\rho$ is a unitary modular tensor category.
\end{thrm}
\begin{proof}
It remains only to demonstrate the modularity condition. Consider an annulus $A$ in the vacuum sector $\sigma_{A}=\rho_{A}^{(\bone)}$. We construct another interlocking immersed annulus $B$ from $A$ by first growing using recovery maps, and then merging using the merging map from Proposition \ref{merging-A1'} as depicted in Fig.~\ref{torus}. By Lemma \ref{disk-to-annulus}, the state $\sigma_B$ on the annulus $B$ is equal to $\sum_{b\in \cL}\frac{d_b^2}{\cD^2}\rho_{B}^{(b)}$.

\begin{figure}
\resizebox{0.55\linewidth}{!}{\input{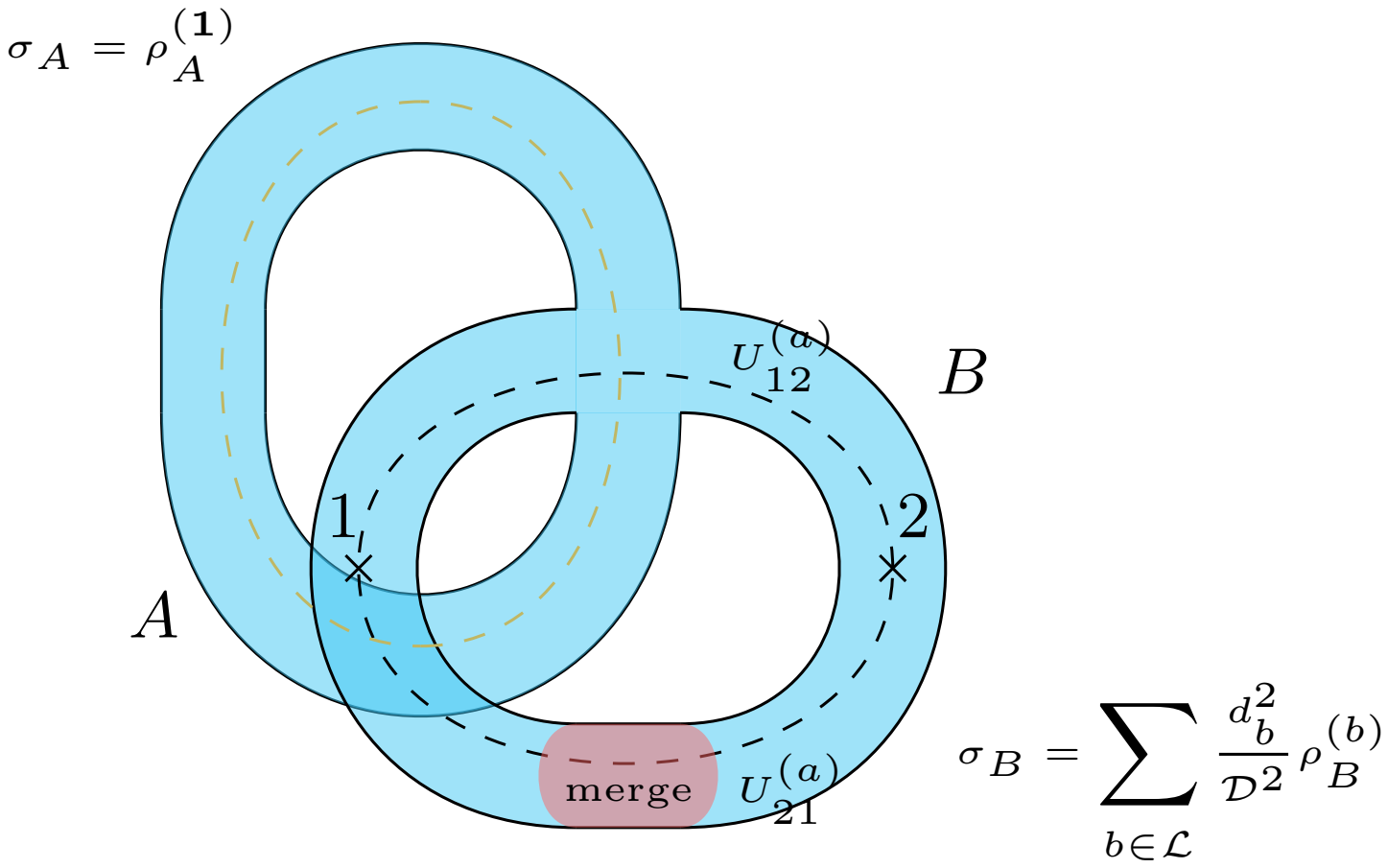}}
\caption{The proof of the modularity condition (Theorem \ref{final-modularity-theorem}) makes use of the geometry of an immersed punctured torus $AB$. A state $\sigma_{AB}$ is constructed by starting with the vacuum sector on an annulus $A$, and then recovering and merging to attach another annulus $B$ to it. The proof is concluded by studying the structure of this state using Lemma \ref{disk-to-annulus} and string operators.}
\label{torus}
\end{figure}

We now consider two distant sites in $B$, labeled $1$ and $2$. Let $U_{12}^{(a)}$ be the splitting operator which creates a pair of $a$, $\overline{a}$ anyons at sites $1,2$ by going one way around the annulus, and let $U_{21}^{(a)}$ be the splitting operator which creates the same anyons by moving the other way around the annulus. Only one of the operators $U_{12}^{(a)}$, $U_{21}^{(a)}$ touches the annulus $A$, and without loss of generality we choose this to be $U_{12}^{(a)}$. This tells us that $\tr_{(A\cup B)\setminus A}(U_{12}^{(a)}\sigma_{A\cup B}U_{12}^{(a)\dagger})=\rho_A^{(a)}$ and $\tr_{(A\cup B)\setminus A}(U_{21}^{(a)}\sigma_{A\cup B}U_{21}^{(a)\dagger})=\rho_A^{(\bone)}$.  Thus,

\begin{equation}
\tr((U_{21}^{(a)})^\dagger U_{12}^{(a)} \sigma_{B})=\delta_{a\bone}.
\end{equation}

Expanding $\sigma_{B}$, this means that

\begin{equation}
\label{orthogonality-relation}
\sum_{b\in \cL}\frac{d_b^2}{\cD^2} \tr((U_{21}^{(a)})^\dagger U_{12}^{(a)} \rho_{B}^{(b)})=\delta_{a\bone}.
\end{equation}

Now, from the string-diagram language, $\tr((U_{21}^{(a)})^\dagger U_{12}^{(a)} \rho_{B}^{(b)}) = \cD S_{ab}/(d_a d_b)$. Additionally, substituting with the formula $S_{\bone b} =d_{b}/\cD$ yields

\begin{equation}
\label{get-S-coofs}
    \frac{d_b^2}{\cD^2} \tr((U_{21}^{(a)})^\dagger U_{12}^{(a)} \rho_{B}^{(b)}) = \frac{1}{d_a}S_{ab}S_{\bone b}.
\end{equation}

Combining Eqs.~\eqref{orthogonality-relation} and~\eqref{get-S-coofs} and using $d_a\delta_{a\bone}=\delta_{a\bone}$ gives

\begin{equation}
\label{orthogonality}
\sum_{b\in \cL}S_{ab}S_{\bone b}=\delta_{a\bone}.
\end{equation}

Now, $S_{ab}=d_a S_{\bone b}$ for every anyon type $a$ which is transparent. This means from Eq.~\eqref{orthogonality} that $d_a\sum_{b\in \cL}(S_{\bone b})^2 = d_a=\delta_{a\bone}$, using $\sum_{b}(S_{\bone b})^2=\sum_{b}d_b^2/\cD^2=1$. Since $d_a\geq 1$, this is only possible when $a=\bone$. Thus, we get that the tensor unit is the only transparent object, as desired.
\end{proof}

\end{document}